\documentclass[pdflatex,sn-mathphys-num]{sn-jnl}

\usepackage{tcolorbox}
\usepackage[T1]{fontenc}
\usepackage[scale=.9]{FiraMono} 

\usepackage{amsmath,amssymb,amsfonts}
\usepackage{graphicx}
\usepackage{textcomp}
\usepackage[dvipsnames,table]{xcolor}
\usepackage[inline]{enumitem}

\usepackage{xspace}
\hypersetup{
    pdfborder={0 0 0}
}
\usepackage[nameinlink]{cleveref}
\makeatletter
\AtBeginDocument
 {
   \def\ltx@label#1{\cref@label{#1}}
   \def\label@in@display@noarg#1{\cref@old@label@in@display{#1}}
\def\label@in@mmeasure@noarg#1{
    \begingroup%
      \measuring@false%
      \cref@old@label@in@display{#1}
    \endgroup}%
 } %
\makeatother

\usepackage{csquotes}
\usepackage{svg}
\usepackage{float}
\newcommand{\vitruv}{%
\textsc{%
V\kern-1pt%
i\kern-.5pt%
t\kern-.5pt%
r\kern-.5pt%
u\kern-.5pt%
v\kern-.5pt%
i\kern-.5pt%
u\kern-.5pt%
s\kern-.5pt%
}\xspace}

\usetikzlibrary{calc}

\def\BibTeX{{\rm B\kern-.05em{\sc i\kern-.025em b}\kern-.08em
    T\kern-.1667em\lower.7ex\hbox{E}\kern-.125emX}}
    
\makeatletter
\newcommand{\linebreakand}{%
  \end{@IEEEauthorhalign}
  \hfill\mbox{}\par
  \mbox{}\hfill\begin{@IEEEauthorhalign}
}
\makeatother

\newcommand{\Metamodel}{Metamodel\xspace}

\definecolor{kit-green}{RGB}{0, 150, 130}
\definecolor{kit-green100}{RGB}{0, 150, 130}
\definecolor{kit-green90}{rgb}{0.1, 0.6294, 0.5588}
\definecolor{kit-green80}{rgb}{0.2, 0.6706, 0.6078}
\definecolor{kit-green75}{rgb}{0.25, 0.6912, 0.6324}
\definecolor{kit-green70}{rgb}{0.3, 0.7118, 0.6569}
\definecolor{kit-green60}{rgb}{0.4, 0.7529, 0.7059}
\definecolor{kit-green50}{rgb}{0.5, 0.7941, 0.7549}
\definecolor{kit-green40}{rgb}{0.6, 0.8353, 0.8039}
\definecolor{kit-green30}{rgb}{0.7, 0.8765, 0.8529}
\definecolor{kit-green25}{rgb}{0.75, 0.8971, 0.8775}
\definecolor{kit-green20}{rgb}{0.8, 0.9176, 0.902}
\definecolor{kit-green15}{rgb}{0.85, 0.9382, 0.9265}
\definecolor{kit-green10}{rgb}{0.9, 0.9588, 0.951}
\definecolor{kit-green5}{rgb}{0.95, 0.9794, 0.9755}

\definecolor{kit-blue}{RGB}{70, 100, 170}
\definecolor{kit-blue100}{RGB}{70, 100, 170}
\definecolor{kit-blue90}{rgb}{0.3471, 0.4529, 0.7}
\definecolor{kit-blue80}{rgb}{0.4196, 0.5137, 0.7333}
\definecolor{kit-blue75}{rgb}{0.4559, 0.5441, 0.75}
\definecolor{kit-blue70}{rgb}{0.4922, 0.5745, 0.7667}
\definecolor{kit-blue60}{rgb}{0.5647, 0.6353, 0.8}
\definecolor{kit-blue50}{rgb}{0.6373, 0.6961, 0.8333}
\definecolor{kit-blue40}{rgb}{0.7098, 0.7569, 0.8667}
\definecolor{kit-blue30}{rgb}{0.7824, 0.8176, 0.9}
\definecolor{kit-blue25}{rgb}{0.8186, 0.848, 0.9167}
\definecolor{kit-blue20}{rgb}{0.8549, 0.8784, 0.9333}
\definecolor{kit-blue15}{rgb}{0.8912, 0.9088, 0.95}
\definecolor{kit-blue10}{rgb}{0.9275, 0.9392, 0.9667}
\definecolor{kit-blue5}{rgb}{0.9637, 0.9696, 0.9833}

\definecolor{kit-red}{RGB}{162, 34, 35}
\definecolor{kit-red100}{RGB}{162, 34, 35}
\definecolor{kit-red90}{rgb}{0.6718, 0.22, 0.2235}
\definecolor{kit-red80}{rgb}{0.7082, 0.3067, 0.3098}
\definecolor{kit-red75}{rgb}{0.7265, 0.35, 0.3529}
\definecolor{kit-red70}{rgb}{0.7447, 0.3933, 0.3961}
\definecolor{kit-red60}{rgb}{0.7812, 0.48, 0.4824}
\definecolor{kit-red50}{rgb}{0.8176, 0.5667, 0.5686}
\definecolor{kit-red40}{rgb}{0.8541, 0.6533, 0.6549}
\definecolor{kit-red30}{rgb}{0.8906, 0.74, 0.7412}
\definecolor{kit-red25}{rgb}{0.9088, 0.7833, 0.7843}
\definecolor{kit-red20}{rgb}{0.9271, 0.8267, 0.8275}
\definecolor{kit-red15}{rgb}{0.9453, 0.87, 0.8706}
\definecolor{kit-red10}{rgb}{0.9635, 0.9133, 0.9137}
\definecolor{kit-red5}{rgb}{0.9818, 0.9567, 0.9569}

\definecolor{kit-yellow}{RGB}{252, 229, 0}
\definecolor{kit-yellow100}{RGB}{252, 229, 0}
\definecolor{kit-yellow90}{rgb}{0.9894, 0.9082, 0.1}
\definecolor{kit-yellow80}{rgb}{0.9906, 0.9184, 0.2}
\definecolor{kit-yellow75}{rgb}{0.9912, 0.9235, 0.25}
\definecolor{kit-yellow70}{rgb}{0.9918, 0.9286, 0.3}
\definecolor{kit-yellow60}{rgb}{0.9929, 0.9388, 0.4}
\definecolor{kit-yellow50}{rgb}{0.9941, 0.949, 0.5}
\definecolor{kit-yellow40}{rgb}{0.9953, 0.9592, 0.6}
\definecolor{kit-yellow30}{rgb}{0.9965, 0.9694, 0.7}
\definecolor{kit-yellow25}{rgb}{0.9971, 0.9745, 0.75}
\definecolor{kit-yellow20}{rgb}{0.9976, 0.9796, 0.8}
\definecolor{kit-yellow15}{rgb}{0.9982, 0.9847, 0.85}
\definecolor{kit-yellow10}{rgb}{0.9988, 0.9898, 0.9}
\definecolor{kit-yellow5}{rgb}{0.9994, 0.9949, 0.95}

\definecolor{kit-orange}{RGB}{223, 155, 27}
\definecolor{kit-orange100}{RGB}{223, 155, 27}
\definecolor{kit-orange90}{rgb}{0.8871, 0.6471, 0.1953}
\definecolor{kit-orange80}{rgb}{0.8996, 0.6863, 0.2847}
\definecolor{kit-orange75}{rgb}{0.9059, 0.7059, 0.3294}
\definecolor{kit-orange70}{rgb}{0.9122, 0.7255, 0.3741}
\definecolor{kit-orange60}{rgb}{0.9247, 0.7647, 0.4635}
\definecolor{kit-orange50}{rgb}{0.9373, 0.8039, 0.5529}
\definecolor{kit-orange40}{rgb}{0.9498, 0.8431, 0.6424}
\definecolor{kit-orange30}{rgb}{0.9624, 0.8824, 0.7318}
\definecolor{kit-orange25}{rgb}{0.9686, 0.902, 0.7765}
\definecolor{kit-orange20}{rgb}{0.9749, 0.9216, 0.8212}
\definecolor{kit-orange15}{rgb}{0.9812, 0.9412, 0.8659}
\definecolor{kit-orange10}{rgb}{0.9875, 0.9608, 0.9106}
\definecolor{kit-orange5}{rgb}{0.9937, 0.9804, 0.9553}

\definecolor{kit-lightgreen}{RGB}{140, 182, 60}
\definecolor{kit-lightgreen100}{RGB}{140, 182, 60}
\definecolor{kit-lightgreen90}{rgb}{0.5941, 0.7424, 0.3118}
\definecolor{kit-lightgreen80}{rgb}{0.6392, 0.771, 0.3882}
\definecolor{kit-lightgreen75}{rgb}{0.6618, 0.7853, 0.4265}
\definecolor{kit-lightgreen70}{rgb}{0.6843, 0.7996, 0.4647}
\definecolor{kit-lightgreen60}{rgb}{0.7294, 0.8282, 0.5412}
\definecolor{kit-lightgreen50}{rgb}{0.7745, 0.8569, 0.6176}
\definecolor{kit-lightgreen40}{rgb}{0.8196, 0.8855, 0.6941}
\definecolor{kit-lightgreen30}{rgb}{0.8647, 0.9141, 0.7706}
\definecolor{kit-lightgreen25}{rgb}{0.8873, 0.9284, 0.8088}
\definecolor{kit-lightgreen20}{rgb}{0.9098, 0.9427, 0.8471}
\definecolor{kit-lightgreen15}{rgb}{0.9324, 0.9571, 0.8853}
\definecolor{kit-lightgreen10}{rgb}{0.9549, 0.9714, 0.9235}
\definecolor{kit-lightgreen5}{rgb}{0.9775, 0.9857, 0.9618}

\definecolor{kit-purple}{RGB}{163, 16, 124}
\definecolor{kit-purple100}{RGB}{163, 16, 124}
\definecolor{kit-purple90}{rgb}{0.6753, 0.1565, 0.5376}
\definecolor{kit-purple80}{rgb}{0.7114, 0.2502, 0.589}
\definecolor{kit-purple75}{rgb}{0.7294, 0.2971, 0.6147}
\definecolor{kit-purple70}{rgb}{0.7475, 0.3439, 0.6404}
\definecolor{kit-purple60}{rgb}{0.7835, 0.4376, 0.6918}
\definecolor{kit-purple50}{rgb}{0.8196, 0.5314, 0.7431}
\definecolor{kit-purple40}{rgb}{0.8557, 0.6251, 0.7945}
\definecolor{kit-purple30}{rgb}{0.8918, 0.7188, 0.8459}
\definecolor{kit-purple25}{rgb}{0.9098, 0.7657, 0.8716}
\definecolor{kit-purple20}{rgb}{0.9278, 0.8125, 0.8973}
\definecolor{kit-purple15}{rgb}{0.9459, 0.8594, 0.9229}
\definecolor{kit-purple10}{rgb}{0.9639, 0.9063, 0.9486}
\definecolor{kit-purple5}{rgb}{0.982, 0.9531, 0.9743}

\definecolor{kit-brown}{RGB}{167, 130, 46}
\definecolor{kit-brown100}{RGB}{167, 130, 46}
\definecolor{kit-brown90}{rgb}{0.6894, 0.5588, 0.2624}
\definecolor{kit-brown80}{rgb}{0.7239, 0.6078, 0.3443}
\definecolor{kit-brown75}{rgb}{0.7412, 0.6324, 0.3853}
\definecolor{kit-brown70}{rgb}{0.7584, 0.6569, 0.4263}
\definecolor{kit-brown60}{rgb}{0.7929, 0.7059, 0.5082}
\definecolor{kit-brown50}{rgb}{0.8275, 0.7549, 0.5902}
\definecolor{kit-brown40}{rgb}{0.862, 0.8039, 0.6722}
\definecolor{kit-brown30}{rgb}{0.8965, 0.8529, 0.7541}
\definecolor{kit-brown25}{rgb}{0.9137, 0.8775, 0.7951}
\definecolor{kit-brown20}{rgb}{0.931, 0.902, 0.8361}
\definecolor{kit-brown15}{rgb}{0.9482, 0.9265, 0.8771}
\definecolor{kit-brown10}{rgb}{0.9655, 0.951, 0.918}
\definecolor{kit-brown5}{rgb}{0.9827, 0.9755, 0.959}

\definecolor{kit-cyan}{RGB}{35, 161, 224}
\definecolor{kit-cyan100}{RGB}{35, 161, 224}
\definecolor{kit-cyan90}{rgb}{0.2235, 0.6682, 0.8906}
\definecolor{kit-cyan80}{rgb}{0.3098, 0.7051, 0.9027}
\definecolor{kit-cyan75}{rgb}{0.3529, 0.7235, 0.9088}
\definecolor{kit-cyan70}{rgb}{0.3961, 0.742, 0.9149}
\definecolor{kit-cyan60}{rgb}{0.4824, 0.7788, 0.9271}
\definecolor{kit-cyan50}{rgb}{0.5686, 0.8157, 0.9392}
\definecolor{kit-cyan40}{rgb}{0.6549, 0.8525, 0.9514}
\definecolor{kit-cyan30}{rgb}{0.7412, 0.8894, 0.9635}
\definecolor{kit-cyan25}{rgb}{0.7843, 0.9078, 0.9696}
\definecolor{kit-cyan20}{rgb}{0.8275, 0.9263, 0.9757}
\definecolor{kit-cyan15}{rgb}{0.8706, 0.9447, 0.9818}
\definecolor{kit-cyan10}{rgb}{0.9137, 0.9631, 0.9878}
\definecolor{kit-cyan5}{rgb}{0.9569, 0.9816, 0.9939}

\definecolor{kit-gray}{RGB}{0, 0, 0}
\definecolor{kit-gray100}{RGB}{0, 0, 0}
\definecolor{kit-gray90}{rgb}{0.1, 0.1, 0.1}
\definecolor{kit-gray80}{rgb}{0.2, 0.2, 0.2}
\definecolor{kit-gray75}{rgb}{0.25, 0.25, 0.25}
\definecolor{kit-gray70}{rgb}{0.3, 0.3, 0.3}
\definecolor{kit-gray60}{rgb}{0.4, 0.4, 0.4}
\definecolor{kit-gray50}{rgb}{0.5, 0.5, 0.5}
\definecolor{kit-gray40}{rgb}{0.6, 0.6, 0.6}
\definecolor{kit-gray30}{rgb}{0.7, 0.7, 0.7}
\definecolor{kit-gray25}{rgb}{0.75, 0.75, 0.75}
\definecolor{kit-gray20}{rgb}{0.8, 0.8, 0.8}
\definecolor{kit-gray15}{rgb}{0.85, 0.85, 0.85}
\definecolor{kit-gray10}{rgb}{0.9, 0.9, 0.9}
\definecolor{kit-gray5}{rgb}{0.95, 0.95, 0.95}

\definecolor{researchareaAcolor}{named}{kit-orange50}
\definecolor{researchareaBcolor}{named}{kit-blue50}
\definecolor{researchareaCcolor}{named}{kit-lightgreen50}
\definecolor{researchareaZcolor}{named}{white}
\usepackage{listings}
\definecolor{backcolor}{RGB}{226, 223, 223}

\lstdefinelanguage{reactions}{
    alsodigit = {},
    keywords=[1]{
    import, as, reactions, in, reaction, to, changes, in, execute, actions, after, attribute, replaced, at, call, routine, match, update, retrieve, corresponding, val, create, element, created, and, inserted, new, with
    },
    xleftmargin=2.5em,
    keywordstyle=[1]\color{Mahogany},
    sensitive=true,
    stringstyle=\color{red},
    numbers=left,
    stepnumber=1,
    showstringspaces=false,
    tabsize=1,
    breaklines=true,
    breakatwhitespace=false,
    basicstyle=\scriptsize\ttfamily,
    print, 
    backgroundcolor=\color{backcolor},
    escapechar=@
}

\lstdefinelanguage{Reactions2}[]{reactions}{
    numbers=none
}

\lstdefinelanguage{neojoin}{
    alsodigit = {},
    keywords=[1]{
        export, to, import, as, from, where, create
    },
    morestring=[b]",
    xleftmargin=2.5em,
    keywordstyle=[1]\color{Mahogany},
    sensitive=true,
    stringstyle=\color{red},
    numbers=left,
    stepnumber=1,
    showstringspaces=false,
    tabsize=1,
    breaklines=true,
    breakatwhitespace=false,
    basicstyle=\scriptsize\ttfamily,
    print, 
    backgroundcolor=\color{backcolor},
    escapechar=@
}

\lstdefinelanguage{javax}[]{Java}{
    alsodigit = {},
    morekeywords = {var},
    xleftmargin=2.5em,
    keywordstyle=[1]\color{Mahogany},
    commentstyle=\color{PineGreen},
    sensitive=true,
    stringstyle=\color{CornflowerBlue},
    numbers=left,
    stepnumber=1,
    showstringspaces=false,
    tabsize=1,
    breaklines=true,
    breakatwhitespace=false,
    basicstyle=\scriptsize\ttfamily,
    print, 
    backgroundcolor=\color{backcolor},
    escapechar=@,
}
\crefname{lstlisting}{listing}{listings}
\Crefname{lstlisting}{Listing}{Listings}

\usetikzlibrary{positioning}
\usetikzlibrary{arrows}
\usetikzlibrary{arrows.meta}
\usetikzlibrary{bending}
\usetikzlibrary{fit}
\usetikzlibrary{petri}
\usetikzlibrary{decorations.markings}
\usetikzlibrary{decorations.pathmorphing}
\usetikzlibrary{decorations.pathreplacing}
\usetikzlibrary{decorations.text}
\usetikzlibrary{fit}
\usetikzlibrary{automata}
\usetikzlibrary{shapes}
\usetikzlibrary{shadows}
\usetikzlibrary{calc}
\usetikzlibrary{patterns}

\pgfdeclareshape{circle vertical split}
{
  \inheritsavedanchors[from=circle]
  \inheritanchorborder[from=circle]
  \inheritanchor[from=circle]{north}
  \inheritanchor[from=circle]{north west}
  \inheritanchor[from=circle]{north east}
  \inheritanchor[from=circle]{center}
  \inheritanchor[from=circle]{west}
  \inheritanchor[from=circle]{east}
  \inheritanchor[from=circle]{mid}
  \inheritanchor[from=circle]{mid west}
  \inheritanchor[from=circle]{mid east}
  \inheritanchor[from=circle]{base}
  \inheritanchor[from=circle]{base west}
  \inheritanchor[from=circle]{base east}
  \inheritanchor[from=circle]{south}
  \inheritanchor[from=circle]{south west}
  \inheritanchor[from=circle]{south east}
  \inheritbackgroundpath[from=circle]
  \foregroundpath{
    \centerpoint%
    \pgf@xc=\pgf@x%
    \pgf@yc=\pgf@y%
    \pgfutil@tempdima=\radius%
    \pgfmathsetlength{\pgf@xb}{\pgfkeysvalueof{/pgf/outer xsep}}%
    \pgfmathsetlength{\pgf@yb}{\pgfkeysvalueof{/pgf/outer ysep}}%
    \ifdim\pgf@xb<\pgf@yb%
      \advance\pgfutil@tempdima by-\pgf@yb%
    \else%
      \advance\pgfutil@tempdima by-\pgf@xb%
    \fi%
    \advance\pgfutil@tempdima by-.5\pgflinewidth%
    \pgfsetshortenstart{0pt}%
    \pgfsetshortenend{0pt}%
    \pgfsetarrows{-}%
    \pgfpathmoveto{\pgfpointadd{\centerpoint}{\pgfqpoint{0pt}{-1\pgfutil@tempdima}}}%
    \pgfpathlineto{\pgfpointadd{\centerpoint}{\pgfqpoint{0pt}{\pgfutil@tempdima}}}%
    \pgfusepath{stroke}%
  }
}

\tikzset{
blueshading/.style={shade, top color=white, bottom color=kit-blue30, draw=kit-blue100, thick},
lightblueshading/.style={shade, top color=white, bottom color=kit-blue15, draw=kit-blue100, thick},
greyshading/.style={shade, top color=white, bottom color=black!30, draw=black!50, thick},
lightgreyshading/.style={shade, top color=white, bottom color=black!15, draw=black!50, thick},
blackshading/.style={shade, top color=black!50, bottom color=black!95, middle color=black!95, draw=black!95, thick},
greenshading/.style={shade, top color=white, bottom color=kit-green30, draw=kit-green100, thick},
lightgreenshading/.style={shade, top color=white, bottom color=kit-green15, draw=kit-green100, thick},
redshading/.style={shade, top color=white, bottom color=kit-red30, draw=kit-red100, thick},
yellowshading/.style={shade, top color=white, bottom color=kit-yellow30, draw=kit-orange100, thick},
maygreenshading/.style={shade, top color=white, bottom color=kit-lightgreen30, draw=kit-lightgreen100, thick},
orangeshading/.style={shade, top color=white, bottom color=kit-orange30, draw=kit-orange100, thick},
purpleshading/.style={shade, top color=white, bottom color=kit-purple30, draw=kit-purple100, thick},
cyanshading/.style={shade, top color=white, bottom color=kit-cyan30, draw=kit-cyan100, thick},
roundbox/.style={rectangle, rounded corners=.5ex}, 
seffaction/.style={rectangle split, rectangle split parts=2, rectangle split part align={center}, text centered, rounded corners},
pcmball/.style={shade, ball color=kit-blue100,circle,fill},
startaction/.style={pcmball,minimum size=1ex},
stopaction/.style={startaction,draw=black,double},
pnplace/.style={circle, draw, minimum size=2em},
pntrans/.style={rectangle, draw, minimum height=2em},
qpnplace/.style={circle vertical split, draw, minimum size=2em},
subnetplace/.style={qpnplace, double},
}

\tikzset{uml box/.style={draw, minimum width=1cm, minimum height=.7cm, text badly centered},
	uml small box/.style={draw, minimum width=.7cm, minimum height=.5cm, text badly centered},
	uml class/.style={rectangle split, rectangle split parts=2, draw, font=\sffamily, rectangle split part align={centered,left}},
	uml full class/.style={rectangle split, rectangle split parts=3, draw, font=\sffamily, rectangle split part align={center,left,left}},
	uml activity/.style={rectangle, draw, rounded corners=.5em, minimum width=.7cm, font=\sffamily, text badly centered},
	uml activity parameter/.style={rectangle, draw, minimum width=.7cm, font=\sffamily, text badly centered},
	uml activity label/.style={font=\footnotesize},
	uml use case/.style={ellipse, draw, font=\sffamily},
	uml directed/.style={thick, -angle 90},
	uml aggregation head/.style={shape=diamond, aspect=.5, anchor=north, thick, draw},
	uml composition head/.style={shape=diamond, aspect=.5, anchor=north, thick, filldraw},
	uml generalization head/.style={shape=isosceles triangle, isosceles triangle apex angle=60, shape border rotate=90, scale=.8, draw, anchor=apex},
	uml role/.style={font=\footnotesize\sffamily},
	uml role start/.style={uml role, near start, auto},
	uml role end/.style={uml role, near end, auto},
	uml cardinality start/.style={uml role, near start, auto},
	uml cardinality end/.style={uml role, near end, auto},
	uml association name/.style={uml role, midway, auto},
	instanceof/.style={-latex,densely dashed},
	uml start state/.style={circle,fill=black},
	uml final state/.style={circle,fill=black,draw=white,very thick, double=black},
	uml pin/.style={draw, fill=white, text width=1ex, minimum height=1ex, inner sep=0},
	uml fork/.style={draw, thick, fill=black, inner sep=0ex, text width=2em},
	uml diamond/.style={diamond, draw, text width=.5em},
	uml abstract/.style={font=\sffamily\itshape},
	uml lifeline/.style={draw, fill=white, text width=0em, anchor=north},
}%

\usepackage[nohyperlinks,printonlyused,nolist]{acronym}
\usepackage{xspace}

\usepackage{graphicx}%
\usepackage{multirow}%
\usepackage{amsmath,amssymb,amsfonts}%
\usepackage{amsthm}%
\usepackage{mathrsfs}%
\usepackage[title]{appendix}%
\usepackage{xcolor}%
\usepackage{textcomp}%
\usepackage{manyfoot}%
\usepackage{booktabs}%
\usepackage{algorithm}%
\usepackage{algorithmicx}%
\usepackage{algpseudocode}%
\usepackage{listings}%

\usepackage{tikz}
\usetikzlibrary{shapes, arrows, arrows.meta, positioning, fit, calc}
\usepackage{pifont}
\newcommand{\cmark}{\ding{51}}
\newcommand{\xmark}{\ding{55}}
\usepackage{hyperref}
\usepackage{xspace}
\usepackage{cleveref}
\usepackage{listings}
\usepackage{xcolor}
\usepackage{graphicx}
\usepackage{booktabs}
\usepackage{tabularx}
\usepackage{subcaption}
\usepackage{multirow}

\newcommand{\vsum}{%
\textsc{%
V\kern-1pt%
-\kern-.5pt%
S\kern-.5pt%
U\kern-.5pt%
M\kern-.5pt%
}\xspace}

\theoremstyle{thmstyleone}%
\newtheorem{theorem}{Theorem}

\newtheorem{proposition}[theorem]{Proposition}%

\theoremstyle{thmstyletwo}%

\theoremstyle{thmstylethree}%
\newtheorem{definition}{Definition}%

\begin{document}

\title[Maturity Levels in Model Changes for Adaptive Control over Inter-Model Consistency Preservation]{Maturity Levels in Model Changes for Adaptive Control over Inter-Model Consistency Preservation}

\author[1]{Razieh Dehghani}
\email{raziyeh.dehghani@kit.edu}

\author[1]{Josua Eyl}
\email{uwpkx@student.kit.edu}

\author[1]{Thomas Weber}
\email{thomas.weber@kit.edu}

\author[1]{Juxhin Abazi}
\email{juxhin.abazi@student.kit.edu}

\author[2]{Thomas Alexander Voelk}
\email{thomas.voelk@kit.edu}

\author[1]{Osama Alhariri}
\email{uowch@student.kit.edu}

\author[2]{Francesco Pio Urbano}
\email{francesco.urbano@kit.edu}

\author[2]{Katharina Baus}
\email{katharina.bause@kit.edu}

\author[2]{Albert Albers}
\email{albert.albers@kit.edu}

\author[2]{Tobias Düser}
\email{tobias.dueser@kit.edu}

\author[1]{Anne Koziolek}
\email{koziolek@kit.edu}

\affil[1]{Institute of Information Security and Dependability (KASTEL), Karlsruhe Institute of Technology (KIT), Karlsruhe, Germany}
\affil[2]{Institute of Product Engineering (IPEK), Karlsruhe Institute of Technology (KIT), Karlsruhe, Germany}

\abstract{
Industry~5.0 calls for human-centric collaboration in which engineers, not automation, decide when tentative work may affect the artifacts of other disciplines. In multi-view model-driven engineering, however, change-driven consistency preservation propagates every change immediately, whether it is an exploratory draft or a released decision, so drafts overwrite reviewed or final artifacts of other engineers.

This paper introduces maturity-aware consistency preservation. Artifacts and changes carry maturity levels; a global policy decides whether a change may update a target artifact; rule-local guards impose stricter conditions on selected, e.g., safety-relevant, relations; configurable strategies handle withheld propagations (blocking, delaying, or human approval); and consequential changes receive a conservatively derived maturity. We formalize the approach for change-driven consistency preservation over bounded maturity lattices, which also cover multi-dimensional readiness, derive the policy from two explicit principles, and show that it adds no non-termination and that maturity labels converge in cyclic networks; withheld propagations are recorded as explicit obligations.

We realize the approach in \vitruv and evaluate it on a braking system and an adaptive cruise control case study with conformance tests and a controlled experiment on 100 synthetic multi-stakeholder edit scripts. The experiment compares immediate propagation, a release-only gate, and the maturity-aware policy. Compared with immediate propagation, the latter reduced propagated updates by 73--81\,\% and eliminated writes of less mature changes into more mature artifacts, at the cost of tracked, tolerated inconsistencies and maturity annotations. The results stem from synthetic workloads; confirming the benefits in industrial practice requires future work, e.g., a study with engineers and real edit histories.
}


\maketitle
\begin{acronym}
    \acro{MBSE}{Model-Based Systems Engineering}
    \acro{MoM}{Model Management}
    \acro{VSUM}[V-SUM]{Virtual Single Underlying Model}
    \acro{VSUMM}[V-SUMM]{V-SUM \Metamodel}
    \acro{CPS}{Cyber-Physical System}
    \acro{CPR}{Consistency Preservation Rule}
    \acro{DSL}{Domain-Specific Language}
    \acro{EMF}{Eclipse Modeling Framework}
    \acro{OSM}{Orthographic Software Modeling}
    \acro{SUM}{Single Underlying Model}
    \acro{SUMM}{Single Underlying \Metamodel}
    \acro{EMF}{Eclipse Modeling Framework}
    \acro{2PL}{Two-Phase Locking}
    \acro{ACID}{Atomicity, Consistency, Isolation, Durability}
    \acro{SPL}{Software Product Line}
    \acro{SPLE}{Software Product Line Engineering}
    \acro{JSON}{JavaScript Object Notation}
    \acro{HTTP}{HyperText Transfer Protocol}
    \acro{VCS}{Version Control System}
    \acro{SQL}{Structured Query Language}
    \acro{OWL}{Web Ontology Language}
\end{acronym}

\section{Introduction}
\label{sec:intro}

Interdisciplinary systems such as vehicles are increasingly developed with Model-Driven Engineering (MDE), in which mechanical, software, safety, and test engineers work on separate but interdependent models~\cite{alfraihi2023trends,cuadrado2014applying}. View-based and multi-view approaches give each stakeholder a tailored view and keep the views consistent through explicit consistency relations~\cite{atkinson2008orthographic,cicchetti2019multi,bruneliere2019feature,meier2020classifying}. A widespread way to preserve this consistency is \emph{change-driven} consistency preservation: executable Consistency Preservation Rules (CPRs) react to each recorded model change and immediately update the dependent models~\cite{klare2021enabling}. We use the \vitruv framework~\cite{klare2021enabling,vitruvtools} as a representative of this class.

Immediate propagation keeps models continuously consistent, but it ignores \emph{how settled} a change is. Engineers routinely perform exploratory, partial edits, for instance trying several braking distances before deciding on one. When every intermediate value is propagated, the models of other disciplines are updated repeatedly with information that is later revised or discarded, and reviewed or final artifacts of other engineers are silently modified by drafts. Research on engineering change management reports that changes propagate through dependent artifacts in ways that are hard to foresee and that late or unexpected changes are a major cost driver~\cite{eckert2004change,clarkson2004predicting,jarratt2011engineering,terwiesch1999managing}. Safety standards accordingly require controlled change management and baselines for released work products~\cite{iso2018road,ieee2012standard}. In change-driven consistency preservation, however, the decision \emph{whether a change is ready to affect another artifact} is not represented at all.

Industry~5.0 calls for human-centric production and engineering, in which automation supports rather than overrides human decisions~\cite{breque2021industry,xu2021industry,leng2022industry}. For multi-view MDE, this raises a concrete question of human--machine collaboration: who decides when the automated propagation of one engineer's work may change the artifacts of another? We address this question by introducing \emph{maturity}, the readiness of an artifact or change ranging from draft to final~\cite{mettler2010towards}, as an explicit control dimension of consistency preservation. Engineers declare how mature their changes and artifacts are; the consistency engine uses this declaration to decide which updates it performs automatically, which it withholds, and which it hands to a human for approval.

Delaying consistency restoration is not new in itself. Inconsistency management argues that inconsistencies should be tolerated and managed rather than eliminated immediately~\cite{balzer1991tolerating,nuseibeh2000leveraging,spanoudakis2001inconsistency}, which recent work applies to inter-model inconsistencies in model-based systems engineering and supports by generating repairs that can be applied later~\cite{feldmann2019managing,kretschmer2021consistent,ohrndorf2021history,marchezan2023generating}, blended modeling relaxes immediacy during editing sessions~\cite{david2023blended}, and version control defers integration until a change set is merged~\cite{altmanninger2009survey,brosch2012introduction}. None of these, however, conditions the automated propagation of an individual change along an individual consistency relation on a declared readiness of the change and of the affected artifacts. This paper investigates:
\begin{itemize}
    \item[\textbf{RQ1}] Under what conditions does immediate propagation of low-readiness changes cause problems in change-driven inter-model consistency preservation?
    \item[\textbf{RQ2}] Can a readiness (maturity) dimension over models and changes be represented and integrated into consistency preservation in a framework-independent way, and with what guarantees?
    \item[\textbf{RQ3}] How does such a maturity-aware mechanism relate to, and differ from, workflow-level controls such as pull requests, and what does it add over them?
    \item[\textbf{RQ4}] Can the mechanism be realized in an existing change-driven framework without breaking the behavior of projects that do not use it?
\end{itemize}

The contributions are:
(i)~a framework-independent formalization of maturity-aware consistency preservation, comprising maturity of artifacts and changes over a bounded lattice, a global propagation policy derived from two explicit principles, rule-local maturity guards, handling strategies, and a conservative maturity for consequential changes;
(ii)~an analysis of its properties, including backward compatibility, termination and convergence of maturity labels in cyclic propagation networks, and the treatment of withheld propagations as explicit consistency-restoration obligations;
(iii)~a realization in \vitruv;
(iv)~an evaluation on two case studies that combines conformance tests with a controlled comparison against immediate propagation and a release-only gate, measuring both benefits and costs; and
(v)~a positioning against inconsistency management, synchronization, collaborative modeling, and pull-request-based development.

Section~\ref{sec:background} introduces the background, including \vitruv. Section~\ref{sec:problem-requirements} states the problem and requirements, and Section~\ref{sec:running-example} presents the running example. Section~\ref{sec:maturity-aware-approach} defines the approach and its properties, and Section~\ref{sec:realization-in-vitruvius} its realization. Section~\ref{sec:evaluation} reports the evaluation, Section~\ref{sec:relatedwork} related work, Section~\ref{sec:discussion} the discussion, and Section~\ref{sec:conclusion} concludes.

\section{Background}
\label{sec:background}

\subsection{Models, Views, and Consistency}
\label{subsec:background-mde}

MDE uses models as purpose-driven abstractions of a system~\cite{france2007model,Stachowiak1973}. A \emph{metamodel} defines the concepts, relations, and constraints to which its models conform~\cite{atkinson2003model}. In the Eclipse Modeling Framework (EMF), metamodels are expressed in \emph{Ecore}, a metamodeling language with classes, attributes, references, enumerations, and annotations; EMF generates Java code from Ecore metamodels and records fine-grained change notifications on model instances. Domain-Specific Languages provide concrete syntax for such metamodels~\cite{van2000domain,krahn2007integrated,erdweg2015evaluating}.

View-based engineering presents each stakeholder with a \emph{view}, a model that exposes selected aspects of the system, constructed according to a \emph{viewpoint}~\cite{finkelstein1992viewpoints,rozanski2012software,burger2016view}. Orthographic Software Modeling derives all views from a single underlying model (SUM)~\cite{atkinson2008orthographic,atkinson2008modeling}; approaches differ in how such a SUM is constructed~\cite{meier2020classifying} and in how consistency among views and models is managed~\cite{cicchetti2019multi,bruneliere2019feature}. When the underlying information is distributed over several models with overlapping content, consistency relations between their metamodels must be specified and maintained. They can be checked and reported~\cite{egyed2011automatically,torres2021systematic}, restored by bidirectional transformations or triple graph grammars~\cite{giese2009from,anjorin2020benchmarking}, or restored by change-driven rules, as in \vitruv.

\subsection{Vitruvius in a Nutshell}
\label{subsec:background-vitruvius}

\vitruv~\cite{klare2021enabling,vitruvtools} realizes view-based development on top of EMF. Its central concepts, which the remainder of this paper uses, are the following.

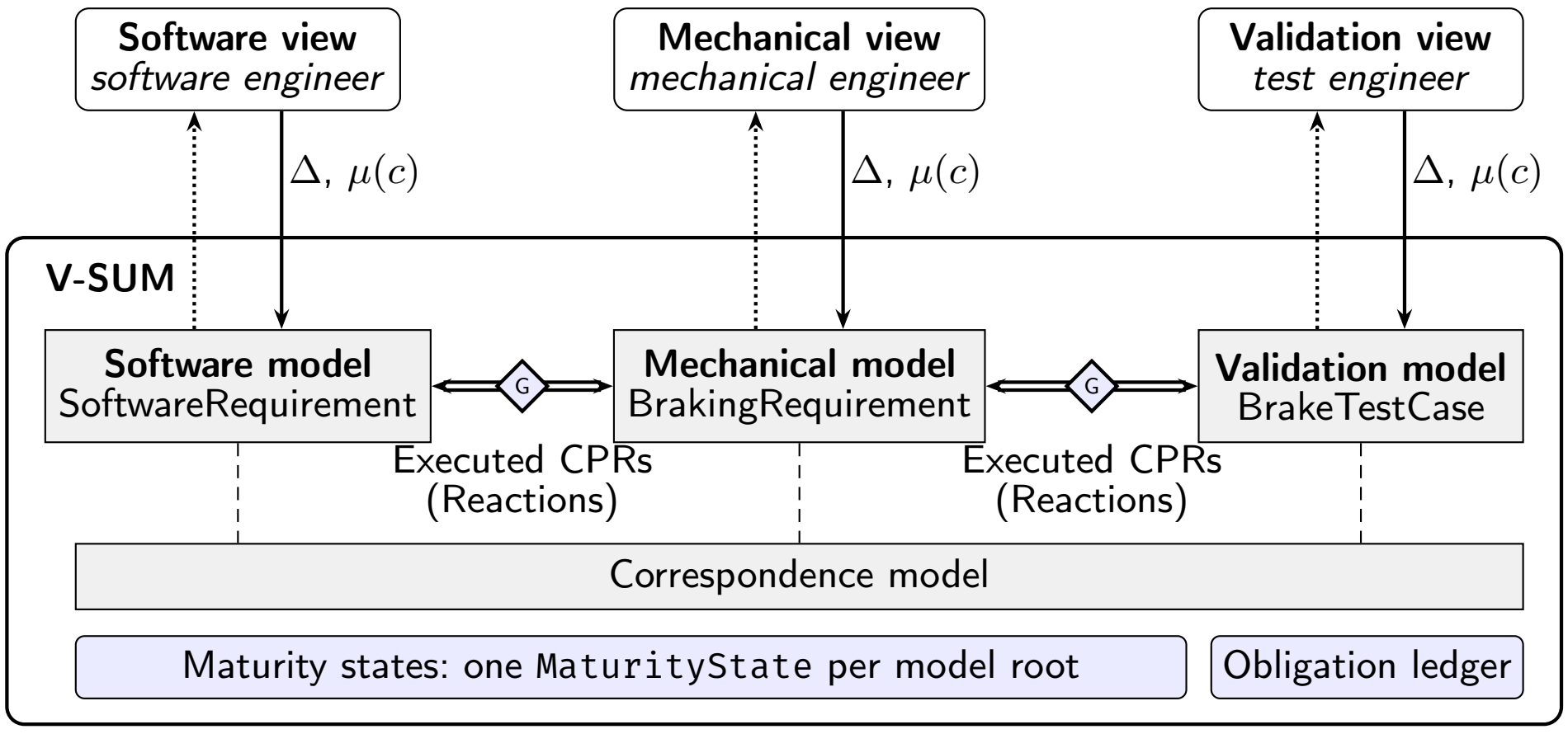
\begin{figure}[t]
\centering
\begin{tikzpicture}[
  font=\sffamily\scriptsize,
  model/.style={draw, fill=gray!12, align=center, inner sep=3pt, minimum width=26mm, minimum height=9mm},
  view/.style={draw, rounded corners=3pt, fill=white, align=center, inner sep=3pt, minimum width=26mm, minimum height=8mm},
  ext/.style={draw, rounded corners=2pt, fill=blue!8, align=center, inner sep=2.5pt, minimum height=5mm},
  gate/.style={draw, fill=blue!8, diamond, inner sep=1.2pt, font=\sffamily\tiny},
  cpr/.style={{Stealth[length=1.6mm]}-{Stealth[length=1.6mm]}, thick, double distance=1pt},
  corr/.style={densely dashed, thin},
  vg/.style={-{Stealth[length=1.6mm]}, densely dotted, thick},
  commit/.style={-{Stealth[length=1.6mm]}, thick}]
  \node[model] (mech) at (0,0)    {\textbf{Mechanical model}\\ BrakingRequirement};
  \node[model] (sw)   at (-4.5,0) {\textbf{Software model}\\ SoftwareRequirement};
  \node[model] (val)  at (4.5,0)  {\textbf{Validation model}\\ BrakeTestCase};
  \foreach \a/\b in {mech/sw, mech/val} {
    \draw[cpr] (\a) -- node[gate] (g\b) {G} (\b);
    \node[below=1.2mm of g\b, align=center] (l\b) {Executed CPRs\\ (\textsf{Reactions})};
  }
  \node[draw, fill=gray!12, minimum width=116mm, minimum height=5mm, anchor=north] (cmod) at ([yshift=-8mm]mech.south) {Correspondence model};
  \node[ext, anchor=north east] (ledger) at ([yshift=-2mm]cmod.south east) {Obligation ledger};
  \path let \p1=(cmod.west), \p2=(ledger.west) in
    node[ext, minimum width=\x2-\x1-2mm, anchor=north west] (mmod) at ([yshift=-2mm]cmod.south west) {Maturity states: one \texttt{MaturityState} per model root};
  \foreach \m in {sw, mech, val} \draw[corr] (\m.south) -- (\m.south |- cmod.north);
  \node[anchor=south west, font=\sffamily\scriptsize\bfseries, inner sep=0pt] (title) at ([yshift=3mm]sw.north west) {V-SUM};
  \node[draw, thick, rounded corners=4pt, inner xsep=3mm, inner ysep=2mm, fit=(title)(sw)(val)(cmod)(mmod)(ledger)] (vsum) {};
  \foreach \m/\v/\r in {sw/Software view/software engineer, mech/Mechanical view/mechanical engineer, val/Validation view/test engineer} {
    \node[view, anchor=south] (v\m) at ([yshift=10mm]\m.north |- vsum.north) {\textbf{\v}\\ \textit{\r}};
    \draw[vg] ([xshift=-3.5mm]\m.north) -- ([xshift=-3.5mm]v\m.south);
    \draw[commit] ([xshift=3.5mm]v\m.south) -- ([xshift=3.5mm]\m.north);
    \node[right=0.5mm, inner sep=0pt] at ([xshift=3.5mm]$(v\m.south)!0.5!(v\m.south |- vsum.north)$) {$\Delta$, $\mu(c)$};
  }
\end{tikzpicture}
\medskip
\caption{The V-SUM of the braking running example. Engineers edit the three models through views; a commit yields a transactional change $\Delta$ annotated with a change maturity $\mu(c)$, which the CPRs propagate between the models using the correspondence model. Gray: \vitruv{} concepts; blue: elements added by the approach, namely the maturity state of each model root, the propagation gate~G on each propagation edge, and the obligation ledger. Legend:
\protect\tikz[baseline=-0.6ex]\protect\draw[-{Stealth[length=1.6mm]}, densely dotted, thick] (0,0) -- (5mm,0); view generation,
\protect\tikz[baseline=-0.6ex]\protect\draw[-{Stealth[length=1.6mm]}, thick] (0,0) -- (5mm,0); commit of a view,
\protect\tikz[baseline=-0.6ex]\protect\draw[{Stealth[length=1.6mm]}-{Stealth[length=1.6mm]}, thick, double distance=1pt] (0,0) -- (6mm,0); CPRs defined between metamodels and executed between models,
\protect\tikz[baseline=-0.6ex]\protect\draw[densely dashed] (0,0) -- (5mm,0); correspondences.}
\label{fig:vsum-braking}
\end{figure}

\paragraph{Virtual single underlying model (V-SUM).} A V-SUM behaves like a SUM but consists of several models conforming to different metamodels, kept consistent by CPRs~\cite{klare2021enabling,10.1145/2489861.2489864}. In this paper, each model has one \emph{model root}, the top-level element of its resource; we call a model root an \emph{artifact}. Engineers do not edit the models directly but through views. Figure~\ref{fig:vsum-braking} shows the V-SUM of the running example of Section~\ref{sec:running-example} together with the elements that the approach adds to it.

\paragraph{Changes.} Every edit of a view is recorded as a sequence of \emph{atomic changes} (\texttt{EChange}s), for example \texttt{ReplaceSingleValuedEAttribute} for setting an attribute value or \texttt{InsertRootEObject} for adding a model root. The atomic changes of one commit form a \texttt{TransactionalChange}. When a view is committed, its transactional change is applied to the underlying models and propagated.

\paragraph{Correspondences.} A \emph{correspondence model} stores links between elements of different models that represent the same or related information, such as a mechanical braking requirement and the software requirement derived from it. CPRs use these links to find the elements they must update.

\paragraph{Consistency preservation rules.} CPRs are grouped into \emph{change propagation specifications}, each responsible for one direction between two metamodels (a \emph{propagation edge}). They are commonly written in the \texttt{Reactions} language~\cite{klare2021enabling}. A \emph{reaction} declares a trigger, for example \texttt{after attribute replaced at software::SoftwareRequirement[targetDeceleration]}, and calls a \emph{routine}. A routine retrieves corresponding elements (\texttt{match}), creates new elements (\texttt{create}), and modifies the target model (\texttt{update}). The \texttt{Reactions} code generator translates these specifications into Java classes. Routines may ask the user through a \texttt{UserInteractor}, for example to resolve an ambiguous reverse mapping.

\paragraph{Propagation.} The \texttt{ChangePropagator} executes, for each transactional change, every change propagation specification whose source metamodel is affected. The modifications made by the rules are recorded as \emph{consequential changes}. In the default \emph{transitive-cyclic} mode, consequential changes are propagated again, also back to models already visited, until no further changes arise. Termination is not enforced by the framework but relies on the CPRs reaching a fixpoint; for instance, a rule that writes a value equal to the current one produces no change. Section~\ref{subsec:formal-properties} relies on this behavior.

\vitruv distinguishes the \emph{methodologist}, who defines metamodels, CPRs, and view types, from the \emph{developers}, who use the resulting views~\cite{klare2021enabling}.

\subsection{Maturity}
\label{subsec:background-maturity}

Maturity describes the readiness of an artifact, ranging from preliminary drafts to finalized states~\cite{mettler2010towards}. Maturity models structure this progression into ordered levels. Top-down models fix the levels in advance, such as CMM and CMMI~\cite{royce2002cmm,paulk1993capability}, whereas bottom-up models derive levels from observed capabilities, such as focus-area maturity models~\cite{buarque2021model,sanchez2017focus,van2010design}. Closer to engineering artifacts, product lifecycle management assigns release states such as \emph{in work}, \emph{released}, and \emph{obsolete} to product data~\cite{stark2022product}, and functional-safety standards require baselines and controlled changes for released work products~\cite{iso2018road}. Technology readiness levels rate the maturity of technologies on a nine-level scale~\cite{Kimmel2020TRA}. In this paper, maturity is attached to individual models and individual changes and is used to control consistency preservation.

\section{Problem Statement and Requirements}
\label{sec:problem-requirements}

\subsection{Maturity-Dependent Change Propagation}
\label{subsec:maturity-dependent-propagation}

In multi-view MDE, a change in one model can require updates of several related models. Conventional change-driven consistency preservation decides whether to propagate a change only on structural grounds: the changed element and feature, the existing correspondences, and the available rules. It does not consider whether the change, or the artifact it modifies, is ready to be relied upon.

\emph{Example.} A mechanical engineer explores the required stopping distance of a braking requirement and tries 38\,m, 45\,m, and 40\,m before releasing 42\,m after review. Meanwhile, the software requirement derived from it has already been reviewed by the software team, and the corresponding brake test case has been frozen as final for a test campaign. Under immediate propagation, each of the four edits recomputes the target deceleration of the software requirement and overwrites the expected stopping distance of the final test case. Three of these updates carry values that were never intended to leave the mechanical view, and a draft value is written into a final artifact owned by another team. Section~\ref{subsec:running-example-without-maturity} replays this situation on the running example.

Propagating a low-maturity change into a higher-maturity artifact is problematic because it silently weakens the reliability of that artifact. Preventing all propagation across maturity boundaries would, however, be too restrictive, since mature changes should still update less mature derived artifacts. The central problem is therefore to decide whether a change may cross a propagation edge based on the maturity of the source artifact, of the triggering change, and of the target artifact, and to define what happens to the propagations that are withheld. Two further aspects arise. First, a consequential change produced by propagation is derived from several inputs of possibly different maturity, so its own maturity must be defined in a way that does not overstate the confidence in the derived information. Second, individual rules, such as safety-relevant reverse propagations, may require a stricter maturity than the propagation edge on which they operate. We expect that a mechanism addressing these concerns reduces premature updates of other engineers' artifacts; whether it does, and at what cost, is examined empirically in Section~\ref{sec:evaluation}.

\subsection{Limitations of Plain Consistency Preservation Rules}
\label{subsec:limitations-plain-reactions}

Rule languages such as \texttt{Reactions} let a rule specify which kind of change it handles and how the target is updated. They offer no language-level way to restrict a rule to changes of a certain maturity. A methodologist can write a manual check into a routine, but the condition is then mixed with the restoration logic, has to be repeated in every rule, and is invisible in the rule declaration. Plain rules also lack a global decision that compares source, change, and target maturity before any rule executes; encoding the same policy consistently in many rules is error-prone and makes later policy changes, such as replacing blocking with human approval, expensive. Finally, plain rules do not assign maturity to the consequential changes they produce, so later steps of a propagation chain cannot be decided reliably.

\subsection{Requirements}
\label{subsec:requirements-maturity-aware-consistency}

From these limitations we derive the following requirements.

\paragraph{R1: Changes can carry maturity information.}
\label{req:changes-maturity-information}
Atomic changes must be able to carry a maturity level. Annotating a change is optional: a change without an explicit level is treated as having a configurable default level, which is the lowest level unless configured otherwise.

\paragraph{R2: Artifacts are associated with maturity states.}
\label{req:model-roots-maturity-states}
The mechanism must be able to determine the maturity of the source and target artifacts of a propagation, again with a configurable default for artifacts without a maturity state.

\paragraph{R3: A global policy guards propagation edges.}
\label{req:global-propagation-policy}
Before a rule executes, a global policy must decide from the source, change, and target maturity whether the change may be propagated along the edge.

\paragraph{R4: Withheld propagations are handled by configurable strategies.}
\label{req:rejected-propagation-strategies}
If the global policy or a rule-local guard classifies a step as non-mature, a configurable strategy must decide whether the step is blocked, executed anyway, delayed, or submitted to a human for approval. Withheld steps must remain visible.

\paragraph{R5: Rules can declare a minimum maturity.}
\label{req:reaction-local-maturity-filters}
Individual rules must be able to declare, in their declaration, the minimum maturity of the triggering change they accept, so that the condition is visible next to the structural trigger.

\paragraph{R6: Propagation does not increase maturity.}
\label{req:propagated-changes-no-upgrade}
A consequential change must not be more mature than the source artifact, the triggering change, or the target artifact it is derived from. This requirement concerns the maturity \emph{value} assigned to consequential changes; it does not constrain the order in which rules execute.

\paragraph{R7: Backward compatibility.}
\label{req:backwards-compatibility}
Projects and rules without maturity information must behave exactly as before, without additional setup.

\paragraph{R8: Explicit levels and policy.}
\label{req:maturity-levels-policy}
The maturity levels and their order must be explicit, at least \texttt{DRAFT}, \texttt{REVIEWED}, and \texttt{FINAL}, and the policy must define the decision for every combination of source, change, and target maturity.

\section{Running Example}
\label{sec:running-example}

The running example is a hybrid braking system with three viewpoints of the same braking requirement: a mechanical, a software, and a validation viewpoint. It is deliberately small so that every propagation can be traced; a second, larger case study is introduced in Section~\ref{subsec:evaluation-acc}.

\subsection{Models and Consistency Relations}
\label{subsec:running-example-overview}
\label{subsec:hybrid-braking-system}

\begin{figure}[t]
\centering
\begin{tikzpicture}[
  font=\sffamily\scriptsize,
  cls/.style={draw, rectangle split, rectangle split parts=2, rectangle split part align={center,left}, align=left, inner sep=2.5pt, fill=white},
  enum/.style={draw, align=center, inner sep=2pt, fill=gray!8},
  mat/.style={draw, rounded corners=2pt, align=center, inner sep=2.5pt, fill=blue!8},
  vp/.style={font=\sffamily\scriptsize\itshape, inner sep=1pt},
  prop/.style={-{Stealth[length=1.8mm]}, thick},
  corr/.style={densely dashed, thick},
  typ/.style={-{Stealth[length=1.5mm,open]}, gray!60!black}]
  \node[cls] (mech) at (0,0) {\textbf{BrakingRequirement}
    \nodepart{two}id: EString\\ name: EString\\ vehicleSpeedKmh: EFloat\\ brakingDistanceM: EFloat\\ responseDistanceBudgetPercent: EFloat\\ vehicleClass: VehicleClass\\ roadSurface: RoadSurface\\ tireCondition: TireCondition};
  \node[mat, anchor=south] (mmech) at ([yshift=4mm]mech.north) {\textbf{MaturityState}\\ mechanical maturity};
  \draw[corr] (mech.north) -- (mmech.south);
  \node[vp, anchor=south] at (mmech.north) {Mechanical viewpoint};
  \node[enum, anchor=north west] (vc) at ([xshift=5mm]mech.north east) {\textit{\guillemotleft enumeration\guillemotright}\\ \textbf{VehicleClass}\\ COMPACT, SEDAN,\\ SUV, TRUCK};
  \node[enum, anchor=north west, minimum width=0pt] (rs) at ([yshift=-1.5mm]vc.south west) {\textit{\guillemotleft enumeration\guillemotright}\\ \textbf{RoadSurface}\\ DRY, WET, ICY};
  \node[enum, anchor=north west] (tc) at ([yshift=-1.5mm]rs.south west) {\textit{\guillemotleft enumeration\guillemotright}\\ \textbf{TireCondition}\\ NEW, USED, WORN};
  \foreach \e in {vc, rs, tc} \draw[typ] (mech.east |- \e.west) -- (\e.west);
  \node[cls, anchor=north east] (sw) at ([xshift=-2mm, yshift=-15mm]mech.south) {\textbf{SoftwareRequirement}
    \nodepart{two}id: EString\\ name: EString\\ targetDeceleration: EFloat\\ maxResponseTimeMs: EFloat\\ sensorSignalVelocity: EString};
  \node[cls, anchor=north west] (val) at ([xshift=12mm, yshift=-15mm]mech.south) {\textbf{BrakeTestCase}
    \nodepart{two}id: EString\\ name: EString\\ requiredSpeedKmh: EFloat\\ expectedStoppingDistanceM: EFloat\\ maximumResponseDistanceM: EFloat\\ vehicleMassKg: EFloat\\ surfaceFrictionCoefficient: EFloat\\ tireGripFactor: EFloat\\ acceptanceTolerancePercent: EFloat};
  \node[vp, anchor=south west] at (sw.north west) {Software viewpoint};
  \node[vp, anchor=south east] at (val.north east) {Validation viewpoint};
  \foreach \n/\m in {sw/software, val/validation} {
    \node[mat, anchor=north] (m\n) at ([yshift=-5mm]\n.south) {\textbf{MaturityState}\\ \m{} maturity};
    \draw[corr] (\n.south) -- (m\n.north);
  }
  \foreach \c/\a/\t in {sw/north east/-1, val/north west/1} {
    \coordinate (x0) at ([xshift=\t*7mm]\c.\a);
    \draw[prop] ([xshift=-3mm]x0 |- mech.south) -- ([xshift=-3mm]x0 |- \c.north);
    \draw[corr] (x0 |- mech.south) -- (x0 |- \c.north);
    \draw[prop] ([xshift=3mm]x0 |- \c.north) -- ([xshift=3mm]x0 |- mech.south);
  }
  \node[anchor=north, inner sep=0pt] at ([yshift=-4mm]current bounding box.south) {%
    \tikz[baseline=-0.6ex]\draw[prop] (0,0) -- (6mm,0);~propagation direction\qquad
    \tikz[baseline=-0.6ex]\draw[corr] (0,0) -- (6mm,0);~correspondence\qquad
    \tikz[baseline=-0.6ex]\draw[typ] (0,0) -- (6mm,0);~attribute type};
\end{tikzpicture}
\medskip
\caption{Braking running example: metamodels of the mechanical, software, and validation viewpoints, their correspondences, the maturity state of each model root, and the propagation directions. All attributes have multiplicity~[1].}
\label{fig:braking-overview}
\end{figure}
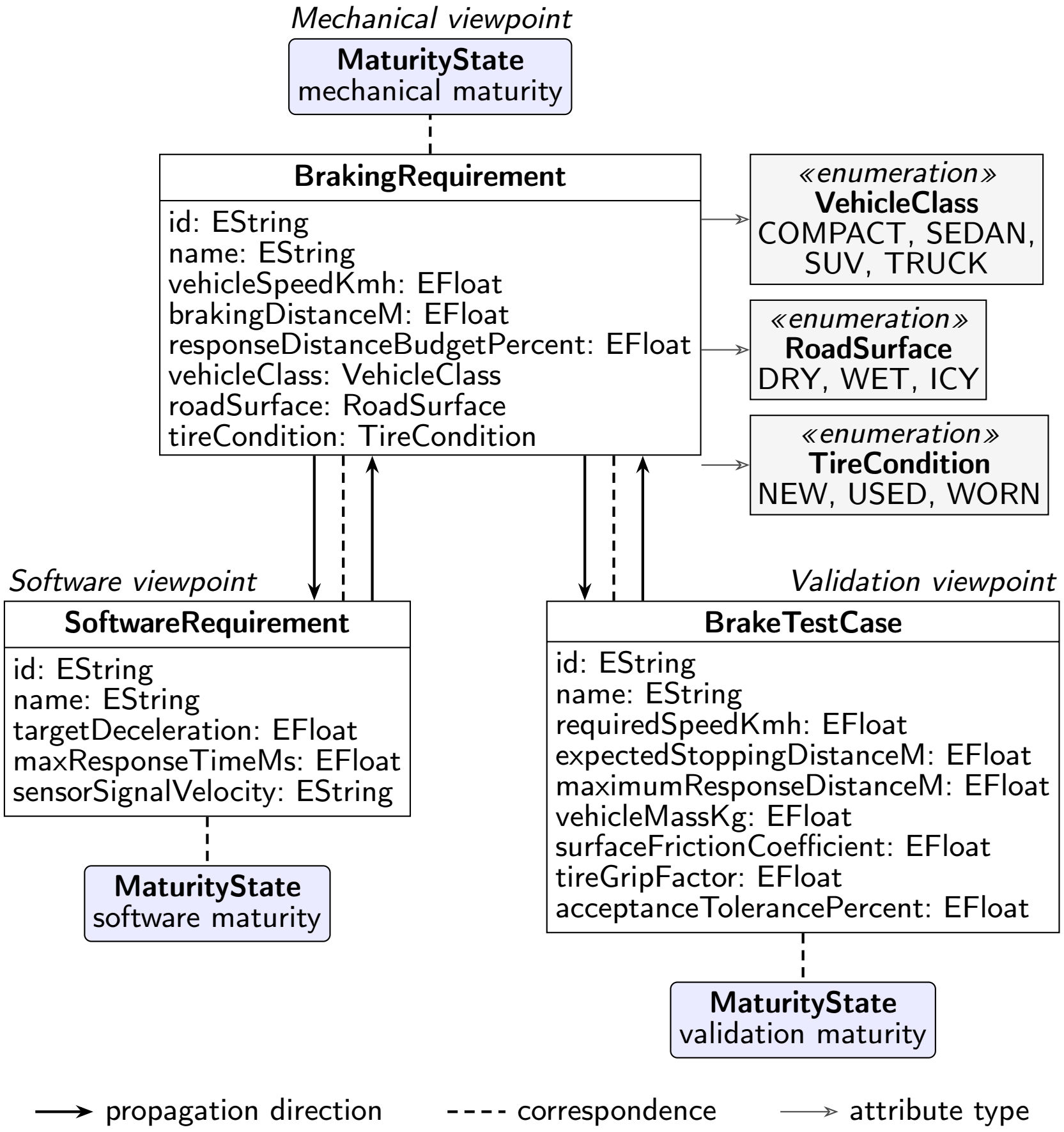

Figure~\ref{fig:braking-overview} shows the three metamodels and their correspondences. The mechanical \texttt{BrakingRequirement} specifies the initial vehicle speed $v$ (km/h), the total stopping distance $s$ (m), the response-distance budget $b$ (the share of $s$ that may be traveled before braking starts, in percent), and the operating conditions \texttt{vehicleClass}, \texttt{roadSurface}, and \texttt{tireCondition}. The software \texttt{SoftwareRequirement} captures the control-oriented interpretation through \texttt{targetDeceleration} and \texttt{maxResponseTimeMs}. The validation \texttt{BrakeTestCase} holds concrete test parameters: required speed, expected stopping distance, maximum response distance, vehicle mass, surface friction coefficient, tire grip factor, and an acceptance tolerance. Each of the three model roots corresponds to its own \texttt{MaturityState} (Section~\ref{subsec:maturity-model}).

Table~\ref{tab:braking-consistency} summarizes the consistency relations. Speed and stopping distance are copied between the mechanical and validation viewpoints. The maximum response distance, the target deceleration, and the maximum response time are derived as
\[
s_{\mathrm{resp}} = s\,\tfrac{b}{100},\qquad
a_{\mathrm{target}} = \frac{(v/3.6)^2}{2\,s\,(1-\tfrac{b}{100})},\qquad
t_{\mathrm{resp}} = \frac{s_{\mathrm{resp}}}{v/3.6}\cdot 1000\,\mathrm{ms}.
\]
The categorical operating conditions are mapped to representative concrete values, and concrete values are mapped back to categories by value ranges. Both mappings are stored as annotations in the Ecore metamodel, so they are not hard-coded in the rules; for example, \texttt{WET} corresponds to friction coefficients $\mu\in[0.26,0.70]$ with representative value $0.58$.

\begin{table}[t]
\centering
\caption{Consistency relations of the braking example ($\rightarrow$ forward, $\leftarrow$ reverse propagation).}
\label{tab:braking-consistency}
\label{tab:braking-validation-consistency}
\label{tab:braking-software-consistency}
\small
\begin{tabular}{@{}p{0.30\textwidth}p{0.08\textwidth}p{0.27\textwidth}p{0.25\textwidth}@{}}
\toprule
Mechanical & Dir. & Other viewpoint & Relation \\
\midrule
speed $v$, distance $s$ & $\leftrightarrow$ & validation: required speed, expected distance & copy \\
$s$, budget $b$ & $\rightarrow$ & validation: max.\ response distance & $s_{\mathrm{resp}}$ \\
vehicle class, road surface, tire condition & $\leftrightarrow$ & validation: mass, friction, grip & representative value / range \\
$v$, $s$, $b$ & $\rightarrow$ & software: target deceleration, max.\ response time & $a_{\mathrm{target}}$, $t_{\mathrm{resp}}$ \\
$s$ or $v$; $b$ or $s$ & $\leftarrow$ & software: target deceleration; max.\ response time & inverse formula, user chooses; \texttt{FINAL} only \\
\bottomrule
\end{tabular}
\end{table}

Two software attributes can also be propagated back to the mechanical viewpoint. A changed target deceleration can be absorbed by the stopping distance or by the vehicle speed, and a changed response time by the budget or by the stopping distance; the user chooses. Because these reverse updates modify safety-relevant mechanical parameters, they are restricted to \texttt{FINAL} software changes by a rule-local guard (last row of Table~\ref{tab:braking-consistency}). No direct relation exists between software and validation; their changes are propagated through the mechanical requirement, which creates two propagation cycles (mechanical--software--mechanical and mechanical--validation--mechanical).

\subsection{The Example with and without Maturity}
\label{subsec:running-example-without-maturity}
\label{subsec:maturity-dependent-propagation-scenarios}

We replay the scenario of Section~\ref{subsec:maturity-dependent-propagation}. The mechanical requirement is \texttt{DRAFT}, the software requirement \texttt{REVIEWED}, and the brake test case \texttt{FINAL}. The mechanical engineer sets the stopping distance to 38, 45, and 40\,m as \texttt{DRAFT} changes and then releases 42\,m as a \texttt{REVIEWED} change. Table~\ref{tab:running-example-trace} contrasts conventional propagation with the maturity-aware policy of Section~\ref{sec:maturity-aware-approach}.

\begin{table}[t]
\centering
\caption{Propagation of four stopping-distance edits with and without maturity (S: software requirement, \texttt{REVIEWED}; V: brake test case, \texttt{FINAL}).}
\label{tab:running-example-trace}
\small
\begin{tabular}{@{}llp{0.24\textwidth}p{0.27\textwidth}@{}}
\toprule
Edit & Change mat. & Immediate & Maturity-aware \\
\midrule
$s=38$ & \texttt{DRAFT} & S and V updated & withheld from S and V \\
$s=45$ & \texttt{DRAFT} & S and V updated & withheld from S and V \\
$s=40$ & \texttt{DRAFT} & S and V updated & withheld from S and V \\
$s=42$ & \texttt{REVIEWED} & S and V updated & S updated; V withheld (obligation) \\
\midrule
\multicolumn{2}{@{}l}{Attribute writes in S and V} & 16 & 2 \\
\multicolumn{2}{@{}l}{Writes of drafts into S or V} & 12 & 0 \\
\multicolumn{2}{@{}l}{Writes into the \texttt{FINAL} test case} & 8 & 0 \\
\bottomrule
\end{tabular}
\end{table}

Under immediate propagation, every exploratory value reaches the software and validation viewpoints; the final test case is changed four times although it was frozen. Under the maturity-aware policy, the three drafts stay in the mechanical viewpoint. The reviewed release updates the reviewed software requirement, but not the final test case: updating a \texttt{FINAL} artifact requires a \texttt{FINAL} change. The withheld update is not lost; it is recorded as an open consistency-restoration obligation (Section~\ref{subsec:convergence}). Because the mechanical requirement is still a draft, even a \texttt{FINAL} release would not reach the final test case (principle P2 in Section~\ref{subsec:propagation-policy}). The obligation is discharged once the mechanical requirement has been promoted to at least \texttt{REVIEWED} and the value is released as \texttt{FINAL}, or earlier if the test owner approves the update through the human-approval strategy. The example also shows the price of the approach: between the release and its approval, the test case is knowingly inconsistent with the mechanical requirement.

The same structural relation is thus evaluated differently depending on maturity, and rule-local guards add a second, stricter level. A software engineer who changes the target deceleration as a \texttt{REVIEWED} change updates the software requirement only. The reverse rule to the mechanical requirement executes only for a \texttt{FINAL} change, even when the global policy would allow a \texttt{REVIEWED} change to update a \texttt{DRAFT} mechanical requirement. A guard therefore never relaxes the global policy. It only adds a condition to it, on top of the structural trigger of the rule (Proposition~\ref{prop:core}).

\section{Maturity-Aware Consistency Preservation}
\label{sec:maturity-aware-approach}
\label{sec:maturity-aware-change-propagation-approach}

This section defines the approach independently of any specific framework. The realization in \vitruv follows in Section~\ref{sec:realization-in-vitruvius}.

\subsection{Overview and Conceptual Architecture}
\label{subsec:approach-overview}

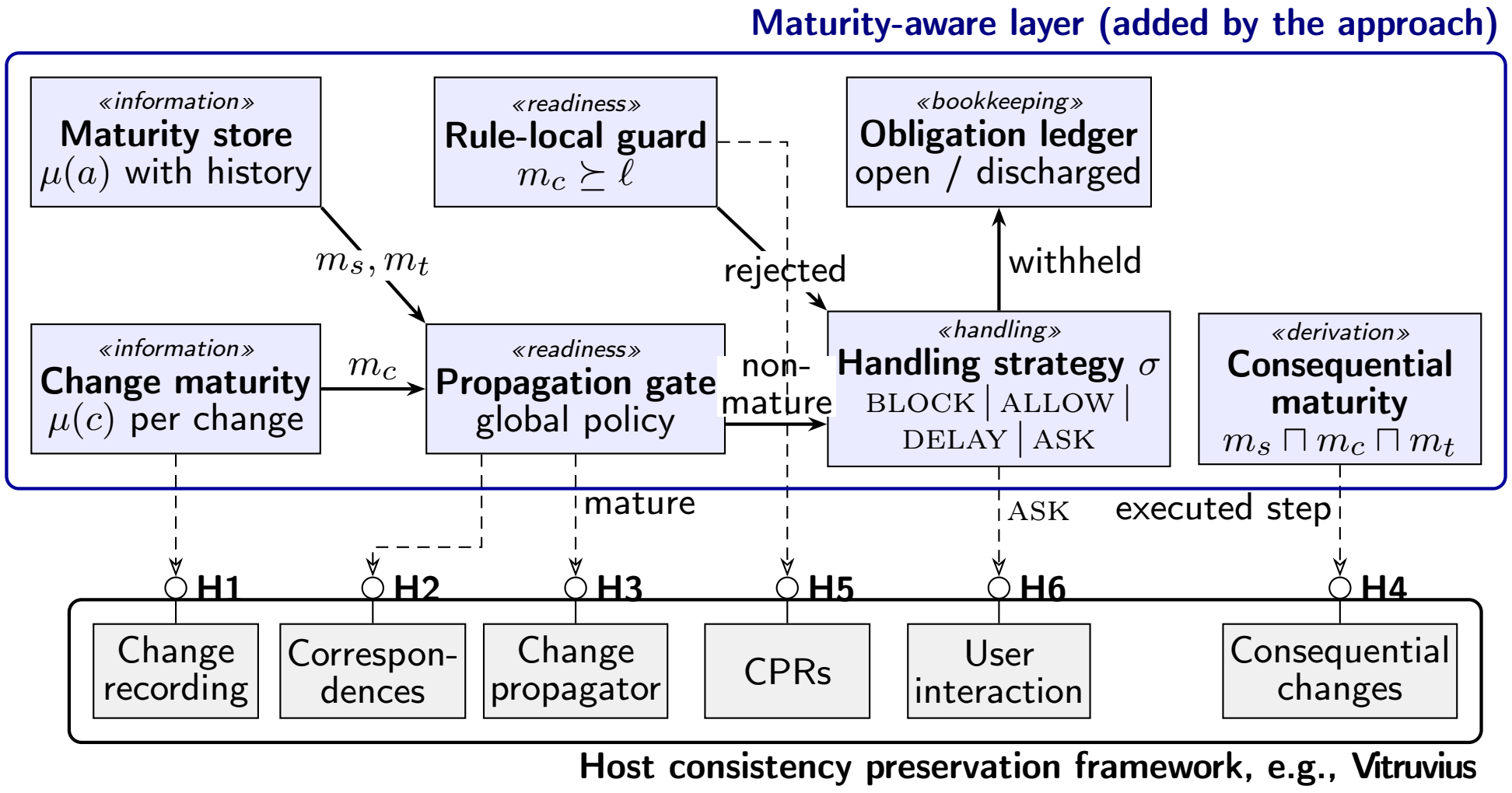
\begin{figure}[t]
\centering
\begin{tikzpicture}[
  font=\sffamily\scriptsize,
  comp/.style={draw, fill=blue!8, align=center, inner sep=2pt, minimum width=24mm, minimum height=11mm},
  hcomp/.style={draw, fill=gray!12, align=center, inner sep=1.5pt, minimum width=14mm, minimum height=8mm},
  st/.style={font=\sffamily\tiny\itshape},
  layer/.style={draw, thick, rounded corners=3pt, inner xsep=2mm, inner ysep=2mm},
  llab/.style={font=\sffamily\scriptsize\bfseries, inner sep=1.5pt},
  flow/.style={-{Stealth[length=1.6mm]}, thick},
  use/.style={-{Stealth[length=1.6mm,open]}, densely dashed},
  hook/.style={circle, draw, fill=white, inner sep=0pt, minimum size=1.8mm},
  hlab/.style={font=\sffamily\scriptsize\bfseries, inner sep=1pt},
  lbl/.style={font=\sffamily\scriptsize, inner sep=0.8pt, fill=white}]
  \newcommand{\stereo}[1]{{\sffamily\fontsize{6pt}{7pt}\selectfont\itshape\guillemotleft #1\guillemotright}}
  \node[comp] (store)  at (0,0)      {\stereo{information}\\ \textbf{Maturity store}\\ $\mu(a)$ with history};
  \node[comp] (annot)  at (0,-2.1)     {\stereo{information}\\ \textbf{Change maturity}\\ $\mu(c)$ per change};
  \node[comp] (guard)  at (3.4,0)    {\stereo{readiness}\\ \textbf{Rule-local guard}\\ $m_c\succeq\ell$};
  \node[comp] (gate)   at (3.4,-2.1)   {\stereo{readiness}\\ \textbf{Propagation gate}\\ global policy};
  \node[comp] (ledger) at (7.0,0)    {\stereo{bookkeeping}\\ \textbf{Obligation ledger}\\ open / discharged};
  \node[comp] (strat)  at (7.0,-2.1)   {\stereo{handling}\\ \textbf{Handling strategy} $\sigma$\\ \textsc{block}\,|\,\textsc{allow}\,|\\ \textsc{delay}\,|\,\textsc{ask}};
  \node[comp] (deriv)  at (9.9,-2.1)   {\stereo{derivation}\\ \textbf{Consequential}\\ \textbf{maturity}\\ $m_s\sqcap m_c\sqcap m_t$};
  \draw[flow] (annot) -- node[lbl, above=0.4mm, fill=none]{$m_c$} (gate);
  \draw[flow] (store.south east) -- node[lbl, pos=0.5]{$m_s, m_t$} (gate.north west);
  \draw[flow] ([yshift=-3mm]gate.east) -- node[lbl, above=0.5mm, align=center]{non-\\ mature} ([yshift=-3mm]gate.east -| strat.west);
  \draw[flow] (guard.south east) -- node[lbl, pos=0.62]{rejected} (strat.north west);
  \draw[flow] (strat) -- node[lbl, right=0.4mm, fill=none]{withheld} (ledger);
  \foreach \n/\x/\t in {rec/0/Change\\ recording, corr/1.675/Correspon-\\ dences, prop/3.4/Change\\ propagator, cpr/5.2/CPRs, ui/7.0/User\\ interaction, cons/9.9/Consequential\\ changes}
    \node[hcomp] (\n) at (\x,-4.5) {\t};
  \foreach \h/\n in {H1/rec, H2/corr, H3/prop, H5/cpr, H6/ui, H4/cons} {
    \node[hook] (o\h) at ([yshift=3mm]\n.north) {};
    \draw (\n.north) -- (o\h);
    \node[hlab, anchor=west] at ([xshift=0.3mm]o\h.east) {\h};
  }
  \draw[use] (annot) -- (oH1);
  \draw[use] (gate) -- node[lbl, right=0.3mm, pos=0.4, fill=none]{mature} (oH3);
  \draw[use] ([xshift=-8mm]gate.south) |- ([yshift=2.5mm]oH2.north) -- (oH2);
  \draw[use] (guard.east) -| (oH5);
  \draw[use] (strat) -- node[lbl, right=0.3mm, pos=0.4, fill=none]{\textsc{ask}} (oH6);
  \draw[use] (deriv) -- node[lbl, left=0.3mm, pos=0.4, fill=none]{executed step} (oH4);
  \node[layer, draw=blue!60!black, fit=(store)(deriv)(annot)(ledger)] (approach) {};
  \node[llab, anchor=south east, text=blue!50!black] at (approach.north east) {Maturity-aware layer (added by the approach)};
  \node[layer, fit=(rec)(cons)] (host) {};
  \node[llab, anchor=north east] at (host.south east) {Host consistency preservation framework, e.g., \vitruv{}};
\end{tikzpicture}
\medskip
\caption{Conceptual architecture. The stereotypes mark the concerns of the maturity-aware layer (blue): \emph{maturity information} (artifact maturity with its history, Def.~\ref{def:effective-maturity}, R2; change maturity, R1), the \emph{readiness decision} (global policy evaluated by the propagation gate, Def.~\ref{def:policy}, R3, R8; rule-local guards, Def.~\ref{def:guard}, R5), the \emph{handling} of non-mature steps (strategies, Def.~\ref{def:strategy}, R4), their \emph{bookkeeping} (obligation ledger, Def.~\ref{def:obligation}), and the \emph{derivation} of consequential maturity (Def.~\ref{def:derivation}, R6). The layer uses the host framework (gray) only through the hooks H1--H6 of Section~\ref{subsec:host-requirements}. Solid arrows: data flow within the layer; dashed arrows: use of a host hook.}
\label{fig:conceptual-architecture}
\end{figure}

Figure~\ref{fig:conceptual-architecture} shows the conceptual architecture. Engineers edit artifacts through views and may annotate their changes with a maturity level; artifact owners maintain the maturity of their artifacts (R1, R2). Before a consistency preservation rule is executed along a propagation edge, a \emph{propagation gate} evaluates the global policy on the maturity of the source artifact, the change, and the target artifact (R3, R8). Rules may additionally declare a minimum change maturity, checked by a \emph{rule-local guard} (R5). Steps classified as non-mature are passed to a configurable \emph{handling strategy} (R4); steps that are not executed are recorded as \emph{obligations} in a ledger. Executed rules produce consequential changes whose maturity is derived conservatively (R6). With default maturity values, the gate always opens (R7). The architecture is conceptual rather than an implementation design: the components of the maturity-aware layer are organized by concern (maturity information, readiness decision, handling, bookkeeping, and derivation), and the layer uses the host framework only through the hooks H1--H6 of Section~\ref{subsec:host-requirements}. Section~\ref{sec:realization-in-vitruvius} describes its realization in \vitruv.

\subsection{Formal Setting}
\label{subsec:formal-setting}

\begin{definition}[Change-driven consistency setting]
\label{def:setting}
A \emph{change-driven consistency setting} is a tuple $(\mathcal{A}, \mathcal{C}, \leftrightsquigarrow, \mathcal{R})$, where $\mathcal{A}$ is a set of \emph{artifacts} (model roots), each conforming to a metamodel; $\mathcal{C}$ is a set of \emph{changes}, where an atomic change modifies one artifact and a transactional change is a finite sequence of atomic changes; ${\leftrightsquigarrow}$ is a \emph{correspondence} relation between elements of different artifacts; and $\mathcal{R}$ is a set of \emph{consistency preservation rules}. Each rule $r\in\mathcal{R}$ belongs to a \emph{propagation edge} from a source to a target metamodel; triggered by a change of a source artifact $a_s$, it restores consistency with a corresponding target artifact $a_t$ by producing \emph{consequential changes} of $a_t$. Applying a rule to a triggering change along $a_s\to a_t$ is a \emph{propagation step}.
\end{definition}
The definition requires only that a framework records atomic changes, relates artifacts through correspondences, and restores consistency by executing rules along directed edges; Section~\ref{subsec:host-requirements} lists the concrete hooks.

\subsection{Three Notions of Maturity}
\label{subsec:maturity-model}

The approach distinguishes three notions, which earlier descriptions tended to conflate.

\emph{Artifact maturity} $\mu(a)$ is the readiness of the content of an artifact $a$ as declared by its owner, for example after a review. It is persistent, has a history, and is changed \emph{only} by explicit maturity transitions, never by propagation.

\emph{Change maturity} $\mu(c)$ is the readiness of the information introduced by one change $c$ as declared by the engineer who makes it, for example \texttt{DRAFT} for an exploratory edit and \texttt{REVIEWED} for a release. It is attached to the change and is not persistent beyond it.

\emph{Consequential maturity} $M_{\mathrm{result}}$ is the maturity that the approach \emph{assigns} to a consequential change produced by a rule. It is not declared by anybody but derived from the maturities of the inputs of the step (Definition~\ref{def:derivation}). It expresses the confidence in the derived information, not a property of the target artifact.

\paragraph{Levels and their meaning.} The instantiation used in this paper has three levels, adopted from common release practice in product lifecycle management and functional safety~\cite{stark2022product,iso2018road}: \texttt{DRAFT} denotes work in progress that has not been checked by anybody but its author; \texttt{REVIEWED} denotes content that has passed a review by a second engineer and may be relied upon by other teams, but is not yet baselined; \texttt{FINAL} denotes baselined content that may only change through a controlled change, for example a released requirement or a test specification frozen for a test campaign. These are the minimal distinctions needed to express that drafts should not travel, that reviewed content may update other reviewed content, and that baselined content needs particular protection. They are an instantiation and not a claim of universality: the definitions below admit any finite set of levels.

\paragraph{Lifecycle.} Artifact maturity is \emph{not} monotonic. An owner may promote an artifact (\texttt{DRAFT}$\to$\texttt{REVIEWED}$\to$\texttt{FINAL}) and may also demote it, for example when a final requirement is reopened by a change request (\texttt{FINAL}$\to$\texttt{DRAFT}). Every transition is appended, with its date, to the artifact's maturity history, so the history is monotonic while the current level is not. Editing a \texttt{FINAL} artifact does not demote it automatically; the edit itself carries a change maturity, and its effect on other artifacts is decided by the policy. The current level is the level of the most recent transition. If two transitions carry the same timestamp, for instance because they were created within the resolution of the clock, the one appended later to the history is taken; since histories are only appended to, the list order reflects the order of recording and makes the result deterministic.

\subsection{Maturity Scale}
\label{subsec:maturity-lattice}

\begin{definition}[Maturity scale]
\label{def:lattice}
A \emph{maturity scale} is a finite bounded lattice $(\mathcal{M},\preceq,\sqcap,\bot,\top)$, where $\preceq$ means ``at most as mature as'' and $\sqcap$ is the greatest lower bound. The instantiation of this paper is the chain $\bot=\texttt{DRAFT}\prec\texttt{REVIEWED}\prec\texttt{FINAL}=\top$, in which $\sqcap$ is the minimum.
\end{definition}

A total order suffices when readiness is judged along one dimension, which is the case for the release levels above. Engineering readiness, however, is often multi-dimensional, for example review status and validation status. Because the definitions only use $\preceq$, $\sqcap$, $\bot$, and $\top$, such readiness can be modeled as a product lattice. For instance, $\mathcal{M}=\{\texttt{D},\texttt{R},\texttt{F}\}\times\{\texttt{untested},\texttt{tested}\}$ is ordered componentwise, and $(\texttt{R},\texttt{tested})\sqcap(\texttt{F},\texttt{untested})=(\texttt{R},\texttt{untested})$. In a non-total scale, two maturities can be incomparable. The policy below then treats a change that is not at least as mature as the target \emph{in every dimension} as non-mature, which is the conservative reading. The properties in Section~\ref{subsec:formal-properties} hold for any finite bounded lattice. The realization implements the three-level chain; extending it to other scales requires replacing the enumeration and its order (Section~\ref{subsec:discussion-generalizability}).

\begin{definition}[Effective maturity]
\label{def:effective-maturity}
Let $\mu:\mathcal{A}\cup\mathcal{C}\rightharpoonup\mathcal{M}$ be a partial maturity assignment and $\delta_{\mathcal{A}},\delta_{\mathcal{C}}\in\mathcal{M}$ default levels. The \emph{effective maturity} $m(x)$ is $\mu(x)$ if defined, and $\delta_{\mathcal{A}}$ or $\delta_{\mathcal{C}}$ otherwise. Applying a default does not modify $\mu$.
\end{definition}

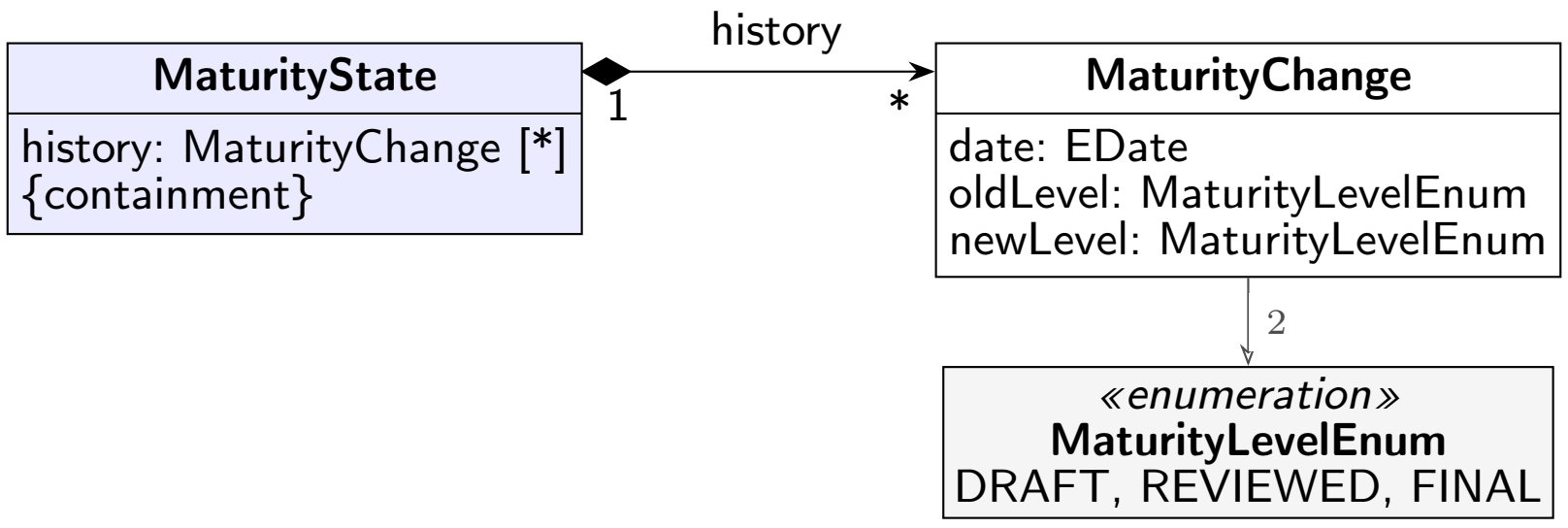
\begin{figure}[t]
\centering
\begin{tikzpicture}[
  font=\sffamily\scriptsize,
  cls/.style={draw, rectangle split, rectangle split parts=2, rectangle split part align={center,left}, align=left, inner sep=2.5pt, fill=white},
  enum/.style={draw, align=center, inner sep=2pt, fill=gray!8},
  typ/.style={-{Stealth[length=1.5mm,open]}, gray!60!black}]
  \node[cls, fill=blue!8, minimum width=24mm] (ms) at (0,0) {\textbf{MaturityState}\nodepart{two}history: MaturityChange [*]\\ \{containment\}};
  \node[cls, anchor=north west] (mc) at ([xshift=24mm]ms.north east) {\textbf{MaturityChange}
    \nodepart{two}date: EDate\\ oldLevel: MaturityLevelEnum\\ newLevel: MaturityLevelEnum};
  \draw[-{Stealth[length=1.8mm]}] ([yshift=-2mm]ms.north east) -- node[above, pos=0.55]{history} node[below, pos=0.1]{1} node[below, pos=0.9]{*} ([yshift=-2mm]mc.north west -| mc.west);
  \fill[draw] ([yshift=-2mm]ms.north east) -- ++(1.6mm,0.9mm) -- ++(1.6mm,-0.9mm) -- ++(-1.6mm,-0.9mm) -- cycle;
  \node[enum, anchor=north] (en) at ([yshift=-6mm]mc.south) {\textit{\guillemotleft enumeration\guillemotright}\\ \textbf{MaturityLevelEnum}\\ DRAFT, REVIEWED, FINAL};
  \draw[typ] (mc.south) -- (en.north) node[midway, right,  fill=white, font=\footnotesize] {2};
\end{tikzpicture}
\medskip
\caption{Maturity-state metamodel for artifact maturity. A \texttt{MaturityState} contains the history of dated level transitions; attributes without explicit multiplicity have multiplicity~[1].}
\label{fig:maturity-state-metamodel}
\end{figure}

Artifact maturity is stored in a separate maturity metamodel, so domain metamodels need not change (Figure~\ref{fig:maturity-state-metamodel}). A \texttt{MaturityState} corresponds to one artifact and holds a history of dated \texttt{MaturityChange} transitions between levels. Change maturity is stored as an optional level on each atomic change. Both defaults are \texttt{DRAFT} unless configured otherwise.

\subsection{Global Propagation Policy}
\label{subsec:propagation-policy}
\label{subsec:framework-independent-formulation}

In the following, $m_s$, $m_c$, and $m_t$ denote the effective maturities of the source artifact, the triggering change, and the target artifact of a propagation step. The policy is derived from two principles:
\begin{description}
\item[P1 (no erosion of the target).] A propagation step must not lower the confidence one may place in the target artifact. Because the step writes information of maturity $m_c$ into an artifact of maturity $m_t$, it is acceptable only if $m_c\succeq m_t$.
\item[P2 (no hand-over from drafts to baselines).] Even a mature change must not carry information from an artifact that its owner still declares as minimal ($m_s=\bot$) into an artifact declared as maximal ($m_t=\top$). The change may have been released, but the artifact it is derived from as a whole has not, so the derived update may depend on unreleased context of the source.
\end{description}

\begin{definition}[Global propagation policy]
\label{def:policy}
A propagation step is \emph{mature} iff
$\mathrm{mature}(m_s,m_c,m_t) \Leftrightarrow (m_c\succeq m_t)\wedge\neg(m_s=\bot\wedge m_t=\top)$,
and \emph{non-mature} otherwise.
\end{definition}

For the three-level chain, the definition yields Table~\ref{tab:maturity-propagation-policy}. Three combinations deserve a comment. First, a \texttt{DRAFT} change into a \texttt{DRAFT} target is mature, so draft artifacts keep receiving all updates, as in conventional propagation (P1 holds trivially). Second, a \texttt{FINAL} change into a \texttt{FINAL} target is mature unless the source is \texttt{DRAFT} (P2). An engineer may well release a single value as \texttt{FINAL} in a model that is still a draft overall; P2 prevents that such a value updates a baselined artifact before the source artifact has at least been reviewed. Third, the source maturity matters \emph{only} through P2. A \texttt{REVIEWED} change from a \texttt{DRAFT} source into a \texttt{REVIEWED} target is mature, because the engineer explicitly vouches for the change.

\begin{table}[t]
\centering
\caption{Global policy for the three-level chain (\cmark\ mature, \xmark\ non-mature). Rows: change maturity; columns: target maturity; the source maturity matters only in the marked cell.}
\label{tab:maturity-propagation-policy}
\small
\begin{tabular}{@{}lccc@{}}
\toprule
Change $\backslash$ Target & \texttt{DRAFT} & \texttt{REVIEWED} & \texttt{FINAL} \\
\midrule
\texttt{DRAFT} & \cmark & \xmark & \xmark \\
\texttt{REVIEWED} & \cmark & \cmark & \xmark \\
\texttt{FINAL} & \cmark & \cmark & \cmark\ unless source is \texttt{DRAFT} (P2) \\
\bottomrule
\end{tabular}
\end{table}

\paragraph{Alternatives.} The policy is a design decision, and the principles make it possible to compare it with the alternatives we considered. A \emph{release-only} policy ($m_c\succeq\texttt{REVIEWED}$, independent of the target) resembles propagating only integrated work. It blocks every draft, even into draft artifacts, and lets a reviewed change modify a final artifact, violating P1. A \emph{source-dominance} policy ($m_s\succeq m_t$) ignores the change maturity and therefore lets exploratory edits of a reviewed model update other reviewed models. A \emph{minimum-based} policy ($m_s\sqcap m_c\succeq m_t$) is stricter than ours: it also blocks a reviewed change from a draft source into a reviewed target, which in our view disregards the engineer's explicit release of the change. Section~\ref{subsec:evaluation-comparison} compares the policy empirically with immediate propagation and the release-only policy.

\subsection{Guards, Strategies, and Consequential Maturity}
\label{subsec:reaction-local-maturity-filtering}
\label{subsec:non-mature-propagation-strategies}
\label{subsec:maturity-of-propagated-changes}

\begin{definition}[Rule-local guard]
\label{def:guard}
A rule may declare a minimum level $\ell\in\mathcal{M}$; its guard is satisfied by a change iff $m_c\succeq\ell$. A rule without a declared level has no guard.
\end{definition}

\begin{definition}[Handling strategy]
\label{def:strategy}
A \emph{handling strategy} $\sigma$ maps a non-mature step and the available interaction context to a decision in $\{\textsc{block},\textsc{allow},\textsc{delay},\textsc{ask}\}$. \textsc{ask} is resolved by a human to \textsc{allow} or \textsc{block}; \textsc{delay} executes the step after a waiting period.
\end{definition}

\begin{definition}[Consequential maturity]
\label{def:derivation}
A consequential change produced by an executed step receives $M_{\mathrm{result}}=m_s\sqcap m_c\sqcap m_t$.
\end{definition}

\begin{definition}[Propagation semantics]
\label{def:semantics}
A step \emph{executes} iff (i) $\mathrm{mature}(m_s,m_c,m_t)$ holds or $\sigma$ decides \textsc{allow} (after \textsc{delay} or \textsc{ask}) for the step, and (ii) for each rule of the step whose guard is not satisfied, $\sigma$ decides \textsc{allow} for that rule; rules whose guard is rejected by $\sigma$ are skipped. A step without a corresponding target artifact (initial creation of the target) always executes. Consequential changes of an executed step receive $M_{\mathrm{result}}$.
\end{definition}

The separation of the policy, which decides \emph{whether} a step is mature, from the strategy, which decides \emph{what happens} to a non-mature step, allows a project to switch between blocking, delayed execution, and human approval without changing the policy or any rule. The guard is evaluated after the structural trigger of the rule has matched. It therefore never makes a rule execute that would not execute without maturity; it only removes executions.

The consequential maturity uses the greatest lower bound because the derived information depends on all three inputs: the triggering change, the context of the source artifact, and the existing content of the target artifact with which it is combined. Any of them may be the weakest link. The result describes the confidence in the derived change and is used only for subsequent propagation decisions. It does not alter the maturity of the target artifact, which only its owner can change. Hence propagated maturity never ``certifies'' an artifact; at most it limits how far derived information travels. A consequence, discussed in Section~\ref{subsec:convergence}, is that the maturity of a change can only decrease along a propagation chain.

\subsection{Properties}
\label{subsec:formal-properties}

\begin{proposition}[Conservativeness]
\label{prop:core}
\label{prop:no-upgrade}
\label{prop:backward-compatibility}
\label{prop:guard-monotone}
\label{prop:policy-table}
For every finite bounded maturity scale:
(a)~For every executed step, $M_{\mathrm{result}}\preceq m_s$, $M_{\mathrm{result}}\preceq m_c$, and $M_{\mathrm{result}}\preceq m_t$.
(b)~If no maturities are assigned and $\delta_{\mathcal{A}}=\delta_{\mathcal{C}}=\lambda$ for some $\lambda\in\mathcal{M}$ (and $\bot\neq\top$), every step is mature, and every guard with $\ell\preceq\lambda$ is satisfied; with the default $\lambda=\bot$ and no declared guards, exactly the steps of the unaugmented system execute.
(c)~Adding a guard to a rule never enables an execution that is not enabled without it, and with the \textsc{block} strategy, the steps executed under the policy are a subset of the steps executed without maturity in the same state.
\end{proposition}
\noindent\emph{Proof sketch.} (a)~follows from the definition of $\sqcap$. (b)~With $m_s=m_c=m_t=\lambda$, $m_c\succeq m_t$ holds, and $m_s=\bot\wedge m_t=\top$ would require $\bot=\lambda=\top$; a guard with $\ell\preceq\lambda$ is satisfied. (c)~Execution is a conjunction of the structural trigger, the policy (or strategy decision), and the guards (or strategy decisions); adding a conjunct or replacing a decision by \textsc{block} can only remove executions.\hfill$\square$

Part (b) is the formal counterpart of requirement R7 and explains why the mechanism is opt-in: as long as a project uses no non-default maturity, nothing changes. Part (c) states that the guard is a refinement and never an override of conventional rule execution.

\subsection{Cycles, Convergence, and Withheld Propagations}
\label{subsec:convergence}

Change-driven consistency preservation in networks of models may contain cycles, as both case studies do. Termination and convergence of consistency restoration in such networks are known to be difficult: no universal execution strategy for networks of bidirectional transformations always terminates with consistent models~\cite{klare2023termination,gleitze2021finding}, and independently developed rules may contradict each other~\cite{klare2019categorization,stevens2020maintaining}. The approach therefore does not assume acyclic networks. It also does not solve the termination problem of the underlying rules; it inherits it. What it guarantees is stated next.

\begin{proposition}[No new non-termination, stable maturity labels]
\label{prop:termination}
(a)~The approach creates no changes of its own: every change it propagates is either a user change or a consequential change of an executed rule. Hence every run of the maturity-aware system is a run of the unaugmented system in which some rule applications are skipped. If the CPR network terminates when an arbitrary subset of rule applications is skipped, then the maturity-aware network terminates as well.
(b)~Artifact maturities are never changed by propagation. Hence maturity cannot feed back through cycles: no sequence of propagation steps, cyclic or not, can raise the maturity of any artifact or change.
(c)~Along every propagation path $c_0\to c_1\to\dots$, the change maturities satisfy $m(c_{i+1})\preceq m(c_i)$ and $m(c_{i+1})\preceq m(a)$ for every artifact $a$ visited so far. In a finite scale, they therefore change at most $h$ times, where $h$ is the height of the scale ($h=2$ for the three-level chain).
\end{proposition}
\noindent\emph{Proof sketch.} (a)~The gate and the guards only decide whether a rule application happens; strategies return \textsc{allow} or \textsc{block}. (b)~Only explicit transitions modify maturity states, and they are not consequential changes of engineering rules. (c)~follows from Proposition~\ref{prop:core}(a) by induction over the path.\hfill$\square$

The premise of (a) holds, for example, in acyclic networks and in networks whose rules only write values that are functions of their inputs and therefore reach a fixpoint when the values are already consistent. The latter holds for both case studies: in a cycle, the echo of a change back to its origin writes the value that the origin already has, which produces no change. Part (c) has a practical consequence that we call \emph{attenuation}. A change that passes through a \texttt{DRAFT} intermediate artifact continues as a \texttt{DRAFT} change, so it is withheld from every later artifact that is \texttt{REVIEWED} or \texttt{FINAL}. Attenuation is intended, because the derived information indeed passed through unreviewed content. It also means that long chains propagate only as far as their least mature artifact allows (Section~\ref{subsec:evaluation-acc}).

\paragraph{Withheld propagations as obligations.} A withheld step leaves a known inconsistency between source and target. The approach makes this explicit:

\begin{definition}[Obligation]
\label{def:obligation}
When a step along $a_s\to a_t$ is not executed, an \emph{obligation} $o=(a_s,\mathit{edge},F,m_s,m_c,m_t,\mathit{reason},t_o)$ is recorded, where $F$ is the set of affected features and $\mathit{reason}$ is the global policy, a guard, or a resolution failure. The obligation is \emph{discharged} at time $t_d$ when a later step along the same edge that covers all features in $F$ executes. An obligation is a \emph{cyclic echo} if $a_t$ lies on the propagation path that led to the step.
\end{definition}

Obligations turn ``inconsistency tolerance'' into tracked work~\cite{balzer1991tolerating,nuseibeh2000leveraging}: no step is withheld silently, and the time an obligation stays open measures the lifetime of the inconsistency. Cyclic echoes are recorded but not treated as work items, because they would only write back what their origin already contains.

\paragraph{Eventual consistency and responsibility.} The approach does \emph{not} guarantee that consistency is eventually restored automatically; doing so would contradict its purpose, which is to let humans decide when information is ready. Instead, it guarantees that every withheld step remains open until one of three explicit human actions discharges it:
(1)~the source engineer \emph{re-releases} the information with a sufficient change maturity, which is the typical case after exploration;
(2)~an artifact owner \emph{promotes or demotes} an artifact, after which later changes pass the policy (for example, promoting a draft source removes the P2 restriction, and promoting intermediate artifacts removes attenuation);
(3)~a reviewer \emph{approves} the step through the human-approval strategy.
Responsibility for open obligations therefore lies with the owner of the source artifact, who must release the information, and with the owner of the target artifact, who must accept or reject it. The ledger provides both with the list of what is pending. Consistency is restored eventually exactly if every obligation is eventually discharged by one of these actions.

\paragraph{Starvation and deadlock.} An obligation \emph{starves} if no such action ever happens, for example if a draft source is never promoted while the target remains final (P2), or if a released change keeps arriving attenuated because an intermediate artifact stays \texttt{DRAFT}. Starvation is visible in the ledger as obligations with growing age. A \emph{deadlock} in the sense of a circular wait cannot occur. Discharging one obligation never requires discharging another, and promotions, re-releases, and approvals are independent actions that no obligation blocks. Two final artifacts in a cycle that both receive reviewed changes from each other, for instance, wait only for their owners' decisions, not for each other.

\subsection{Missing and Ambiguous Maturity Information}
\label{subsec:approach-missing-ambiguous-maturity-information}

Missing maturity is handled by the defaults of Definition~\ref{def:effective-maturity}. \emph{Ambiguity} is different: several maturity states may correspond to one artifact, several target artifacts may match one edge, or one transactional change may affect several source artifacts. The gate then cannot evaluate the policy. Two treatments are possible. \emph{Fail-open} executes the step as if maturity did not exist; \emph{fail-closed} classifies it as non-mature and passes it to the handling strategy, which by default blocks it and records an obligation. Fail-open preserves R7 for projects whose maturity metadata are incomplete or inconsistent, for example during the introduction of the approach, and is therefore the default. For safety-relevant projects, fail-open is inappropriate: an inconsistent maturity state must not lead to a silent update of a final artifact. Such projects should configure fail-closed, which the realization supports (Section~\ref{subsec:realization-propagation-gate}).

\subsection{Requirements on a Host Framework}
\label{subsec:host-requirements}

The definitions above use only the setting of Definition~\ref{def:setting}. A framework can host the approach if it provides the following hooks:
\begin{description}
\item[H1] a change representation to which a maturity value can be attached per atomic change, or at least per transaction;
\item[H2] a way to determine the source artifact of a change and the target artifact of an edge, for example through correspondences or trace links;
\item[H3] an interception point before the rules of an edge execute, where the step can be suppressed;
\item[H4] a way to tag the changes produced by rules, so that their consequential maturity can be set;
\item[H5] (optional, for R5) a rule-level precondition that can refer to the triggering change;
\item[H6] (optional, for \textsc{ask}) a user-interaction facility.
\end{description}

\paragraph{Hypothetical integration in a TGG-based synchronizer.} Incremental synchronizers based on triple graph grammars~\cite{schurr1995specification,giese2009from,fritsche2021avoiding} take a delta on one model and apply forward or backward rules to update the other model and the correspondence graph. Here, H1 corresponds to annotating the input delta. The source and target graphs of a TGG play the role of $a_s$ and $a_t$ (H2), so their maturity can be stored in a separate maturity model, as in our realization. H3 is the point before the synchronization of a delta in one direction starts, H4 is the delta produced by the synchronizer, and H5 is an application condition of a TGG rule that refers to the delta's maturity. One difference is that a TGG synchronizer processes a delta in one direction as a whole. Rule-local guards would therefore suppress individual rule applications inside one synchronization run, and the correspondence graph would have to remain consistent with the partially synchronized models. Concurrent synchronization with conflict resolution~\cite{hermann2012concurrent,weidmann2020search} is a natural place for the handling strategy.

\paragraph{Limits.} State-based, batch-oriented transformations that recompute a target from a source without recording atomic changes lack H1. In such settings, change maturity can only be approximated by the maturity of a whole transformation run or of a computed difference~\cite{kehrer2011rule}, and the guard of R5 degenerates to a condition on the run. We have not implemented the approach outside \vitruv; the hooks above describe what an integration needs, not evidence that it works equally well elsewhere.

\section{Realization in Vitruvius}
\label{sec:realization-in-vitruvius}

This section describes how the approach is realized in \vitruv (Section~\ref{subsec:background-vitruvius}). The extended framework, the case studies, and the experiment are available in the replication package~\cite{reviewpackage2026} (see the Data Availability statement). Table~\ref{tab:concept-mapping} maps the concepts of Section~\ref{sec:maturity-aware-approach} and the host hooks of Section~\ref{subsec:host-requirements} to the realization; we focus on the design decisions rather than on code.

\begin{table}[t]
\centering
\caption{Concepts, host hooks, and their \vitruv realization.}
\label{tab:concept-mapping}
\small
\begin{tabular}{@{}p{0.42\textwidth}p{0.52\textwidth}@{}}
\toprule
Concept (Section~\ref{sec:maturity-aware-approach}) & \vitruv realization \\
\midrule
Artifact $a$, change, correspondence (Def.~\ref{def:setting}) & model root, \texttt{EChange}/\texttt{TransactionalChange}, correspondence model \\
Scale $(\mathcal{M},\preceq)$ (Def.~\ref{def:lattice}) & \texttt{MaturityLevelEnum} (\texttt{DRAFT} $\prec$ \texttt{REVIEWED} $\prec$ \texttt{FINAL}) \\
Assignment $\mu$, defaults (Def.~\ref{def:effective-maturity}); H1 & optional level on \texttt{EChange}; \texttt{MaturityState} with history; \texttt{DefaultMaturityFactory} \\
Global policy (Def.~\ref{def:policy}); H2, H3 & gate in \texttt{ChangePropagator}; policy pluggable via \texttt{MaturityPropagationPolicy} \\
Guard (Def.~\ref{def:guard}); H5 & \texttt{where maturity} clause in \texttt{Reactions} \\
Strategy (Def.~\ref{def:strategy}); H6 & \texttt{NonMaturePropagationStrategy} and registry; \texttt{UserInteractor} \\
Consequential maturity (Def.~\ref{def:derivation}); H4 & tagging of recorded consequential changes \\
Obligations (Def.~\ref{def:obligation}) & \texttt{DeferredPropagationLedger}, \texttt{RecordingNonMatureStrategy} \\
Fail-open / fail-closed (Sec.~\ref{subsec:approach-missing-ambiguous-maturity-information}) & \texttt{MaturityResolutionFailurePolicy} \\
\bottomrule
\end{tabular}
\end{table}

\subsection{Maturity of Changes and Artifacts}
\label{subsec:realization-maturity-representation}

The Ecore metamodel of atomic changes was extended with an optional maturity attribute. An explicitly assigned value is preserved when changes are copied, resolved, or propagated; an unset value remains unset and is resolved through the configurable default when needed, so the default is never written back. Views can be configured with a default change maturity, so an engineer can work in a ``draft view'' without annotating every edit.

A transactional change may contain atomic changes of different maturity, whereas a propagation decision needs one change maturity. The propagator therefore splits such a transaction into maximal consecutive batches of equal effective maturity, preserving the order of atomic changes. For example, a sequence \texttt{DRAFT}, \texttt{DRAFT}, \texttt{REVIEWED}, \texttt{FINAL}, \texttt{FINAL}, \texttt{DRAFT} yields four batches. User-interaction results recorded for the original transaction are copied to each batch, so replays do not repeat dialogs.

Artifact maturity is stored as a \texttt{MaturityState} that corresponds to the model root. Its current level is taken from the history as described in Section~\ref{subsec:maturity-model}: the entry with the latest timestamp, and the later list entry if timestamps are equal. Entries without a date, which occur only in legacy histories, are ignored if dated entries exist; otherwise the last entry is taken. Maturity states are created by dedicated rules whenever an engineering root is created, initially as \texttt{DRAFT}; domain metamodels remain unchanged.

\subsection{Propagation Gate, Fail-Closed Mode, and Ledger}
\label{subsec:realization-propagation-gate}

The gate is located in the \texttt{ChangePropagator}, before a change propagation specification executes. For each batch and specification, it determines the source root from the elements affected by the batch, follows correspondences from the source root to a root conforming to the target metamodel, and evaluates the configured \texttt{MaturityPropagationPolicy} on the effective maturities. The default policy is that of Definition~\ref{def:policy}; the immediate and release-only policies used as baselines in Section~\ref{sec:evaluation} can be selected without changing any rule. If no target root exists yet, the gate opens, which allows initial creation.

If the gate cannot resolve the maturity unambiguously, it applies the configured \texttt{MaturityResolutionFailurePolicy}. Under \texttt{FAIL\_OPEN}, the default, the specification executes as without maturity and the problem is logged. Under \texttt{FAIL\_CLOSED}, the step is treated as non-mature and passed, with the reason \emph{resolution failure}, to the handling strategy. For consequential changes, the propagator tags each change recorded during rule execution with $m_s\sqcap m_c\sqcap m_t$; if this metadata cannot be resolved, it logs the problem and uses the triggering change maturity. This fallback may overstate the consequential maturity; under fail-closed, however, such a step executes only if the strategy explicitly allowed it.

Every non-mature decision carries a \texttt{NonMatureDecisionContext}: source artifact, target metamodel, the three maturities, the reason (global policy, guard, or resolution failure), the affected features, and whether the step is a cyclic echo. An echo is detected by walking back the chain of transactions that led to the current one and checking whether the target root was already a source on it. The \texttt{RecordingNonMatureStrategy} wraps any strategy and records each step the strategy does not execute as an obligation in the \texttt{DeferredPropagationLedger}. Before a specification executes, the ledger discharges the open obligations of the same edge whose features are covered by the executing batch. Obligations carry a logical timestamp, which yields their lifetime in propagation steps. The ledger is held in memory; making it persistent across sessions, for example as part of the V-SUM, is future work.

\subsection{Handling Strategies}
\label{subsec:realization-non-mature-strategies}

Listing~\ref{lst:realization-non-mature-propagation-strategy-interface} shows the strategy interface. It separates decisions on transaction-level steps rejected by the gate from decisions on atomic changes rejected by a rule-local guard, because the latter are made inside generated rule code, where only the atomic change and the rule's \texttt{UserInteractor} are available. The context-aware method was added with a default implementation, so existing strategies continue to work unchanged. The strategy is held by a central registry that the gate and the generated rules share; the registry also holds the policy and the resolution-failure mode.

\begin{lstlisting}[
language=javax,
caption={Interface for handling non-mature steps.},
label={lst:realization-non-mature-propagation-strategy-interface}
]
public interface NonMaturePropagationStrategy {
  // global policy rejected the step (transaction level)
  boolean shouldPropagate(VitruviusChange<?> change,
      InternalUserInteractor userInteractor);
  // same, with source, target, maturities, reason, features
  default boolean shouldPropagate(VitruviusChange<?> change,
      InternalUserInteractor userInteractor,
      NonMatureDecisionContext context) {
    return shouldPropagate(change, userInteractor);
  }
  // a rule-local `where maturity` guard rejected the change
  boolean shouldPropagateInReaction(EChange<?> change,
      UserInteractor userInteractor);
}
\end{lstlisting}

Four strategies are provided. \texttt{BlockNonMaturePropagationStrategy}, the default, rejects every non-mature step. \texttt{AlwaysPropagateNonMatureStrategy} executes it anyway. \texttt{DelayedNonMatureStrategy} executes it after a configured waiting period. \texttt{HumanApprovalNonMatureStrategy} asks the user to accept, deny, or delay; cancelling the dialog counts as denial.

\subsection{Rule-Local Guards in the Reactions Language}
\label{subsec:realization-reactions-language}

The \texttt{Reactions} grammar was extended by an optional \texttt{where maturity} clause directly after the reaction name (Listing~\ref{lst:braking-final-software-reactions}). For each reaction, the code generator emits the required level and a check that compares the effective change maturity with it. The generated matching code evaluates the structural trigger first and the guard second, and calls the strategy's reaction-level method only for changes that match structurally but fail the guard. Hence, a guard cannot cause an execution that the trigger alone would not cause (Proposition~\ref{prop:core}(c)), and reactions without the clause are generated exactly as before.

\begin{lstlisting}[
language=reactions,
caption={Rule-local guards on the reverse software reactions of the braking example.},
label={lst:braking-final-software-reactions}
]
reaction SoftwareRequirementTargetDecelerationChanged {
    where maturity FINAL
    after attribute replaced at
        software::SoftwareRequirement[targetDeceleration]
    call resolveTargetDecelerationChange(affectedEObject)
}

reaction SoftwareRequirementMaxResponseTimeChanged {
    where maturity FINAL
    after attribute replaced at
        software::SoftwareRequirement[maxResponseTimeMs]
    call resolveMaxResponseTimeChange(affectedEObject)
}
\end{lstlisting}

\subsection{Case-Study Implementations}
\label{subsec:realization-braking-case-study}

The braking example of Section~\ref{sec:running-example} is implemented with four \texttt{Reactions} segments (mechanical to software and to validation, and back) plus three segments that create maturity states. Formulas and the operating-condition mappings are kept in Java helper classes, so the reactions contain only trigger selection, correspondence navigation, and updates. Reverse reactions exist only where an inverse or a user choice is defined; invalid inputs are corrected interactively before they are used. The second case study, an adaptive cruise control, is described in Section~\ref{subsec:evaluation-acc}. Both are separate \vitruv applications that use the unmodified generic infrastructure.

\section{Evaluation}
\label{sec:evaluation}

The evaluation addresses two different questions. The first is whether the realization behaves as specified, which is a prerequisite for any further claim but, as the policies are deterministic, largely confirms the implementation. The second, which matters for the research questions, is what maturity-aware propagation changes compared with alternatives, and at what cost. We therefore combine conformance tests on two case studies (Section~\ref{subsec:evaluation-conformance}) with a controlled comparison against conventional immediate propagation and a release-only gate (Section~\ref{subsec:evaluation-comparison}). All artifacts and raw data are available in the replication package~\cite{reviewpackage2026}.

\subsection{Evaluation Questions}
\label{subsec:evaluation-questions}

\begin{description}
\item[EQ1 (Global policy).] Does the gate execute exactly the steps permitted by Definition~\ref{def:policy}, also along chains and cycles?
\item[EQ2 (Rule-local guard).] Do \texttt{where maturity} guards restrict exactly the guarded rules to sufficiently mature changes?
\item[EQ3 (Consequential maturity).] Are explicit maturities preserved and consequential maturities derived as in Definition~\ref{def:derivation}?
\item[EQ4 (Backward compatibility).] Do rules and models without maturity information behave as before?
\item[EQ5 (Handling and obligations).] Can withheld steps be blocked, allowed, delayed, or approved, and are withheld steps recorded and discharged as obligations?
\item[EQ6 (Effect and cost).] Compared with immediate propagation and a release-only gate, how does maturity-aware propagation affect the number of propagated and later superseded updates, writes into more mature artifacts, the extent and lifetime of inconsistency, and the effort for interactions and maturity annotations?
\end{description}

EQ1--EQ5 are conformance questions; EQ6 addresses RQ1 and the benefit part of RQ3 empirically.

\subsection{Second Case Study: Adaptive Cruise Control}
\label{subsec:evaluation-acc}

\begin{figure}[t]
\centering
\begin{tikzpicture}[
  font=\sffamily\scriptsize,
  vp/.style={draw, align=center, inner sep=3pt, minimum width=30mm, minimum height=10mm, fill=gray!8},
  arr/.style={-{Stealth[length=1.8mm]}, thick},
  lab/.style={align=center, inner sep=2pt},
  vpl/.style={font=\sffamily\scriptsize\itshape, inner sep=1pt}]
  \node[vp] (req) at (0,0)      {\textbf{SystemRequirement}\\ speed, gap, ASIL};
  \node[vp] (saf) at (6.2,0)    {\textbf{SafetyGoal}\\ ASIL, FTTI};
  \node[vp] (arc) at (6.2,-2.6) {\textbf{ControlComponent}\\ ASIL, cycle time};
  \node[vp] (tst) at (0,-2.6)   {\textbf{AccTestCase}\\ speed, gap, ASIL};
  \node[vpl, anchor=south] at (req.north) {Requirements engineering};
  \node[vpl, anchor=south] at (saf.north) {Functional safety};
  \node[vpl, anchor=north] at (arc.south) {Architecture};
  \node[vpl, anchor=north] at (tst.south) {Testing};
  \draw[arr] ([yshift=2mm]req.east) -- node[lab, above]{create; ASIL, FTTI} ([yshift=2mm]saf.west);
  \draw[arr] ([yshift=-2mm]saf.west) -- node[lab, below]{ASIL, \textbf{FINAL} only} ([yshift=-2mm]req.east);
  \draw[arr] (saf) -- node[lab, right]{create; ASIL,\\ cycle time} (arc);
  \draw[arr] ([xshift=-5mm]req.south) -- node[lab, left]{create; speed,\\ gap, ASIL} ([xshift=-5mm]tst.north);
  \draw[arr] ([xshift=5mm]tst.north) -- node[lab, right]{speed, gap} ([xshift=5mm]req.south);
\end{tikzpicture}
\medskip
\caption{ACC case study: four viewpoints, propagation edges, and the guarded reverse rule.}
\label{fig:acc-overview}
\end{figure}
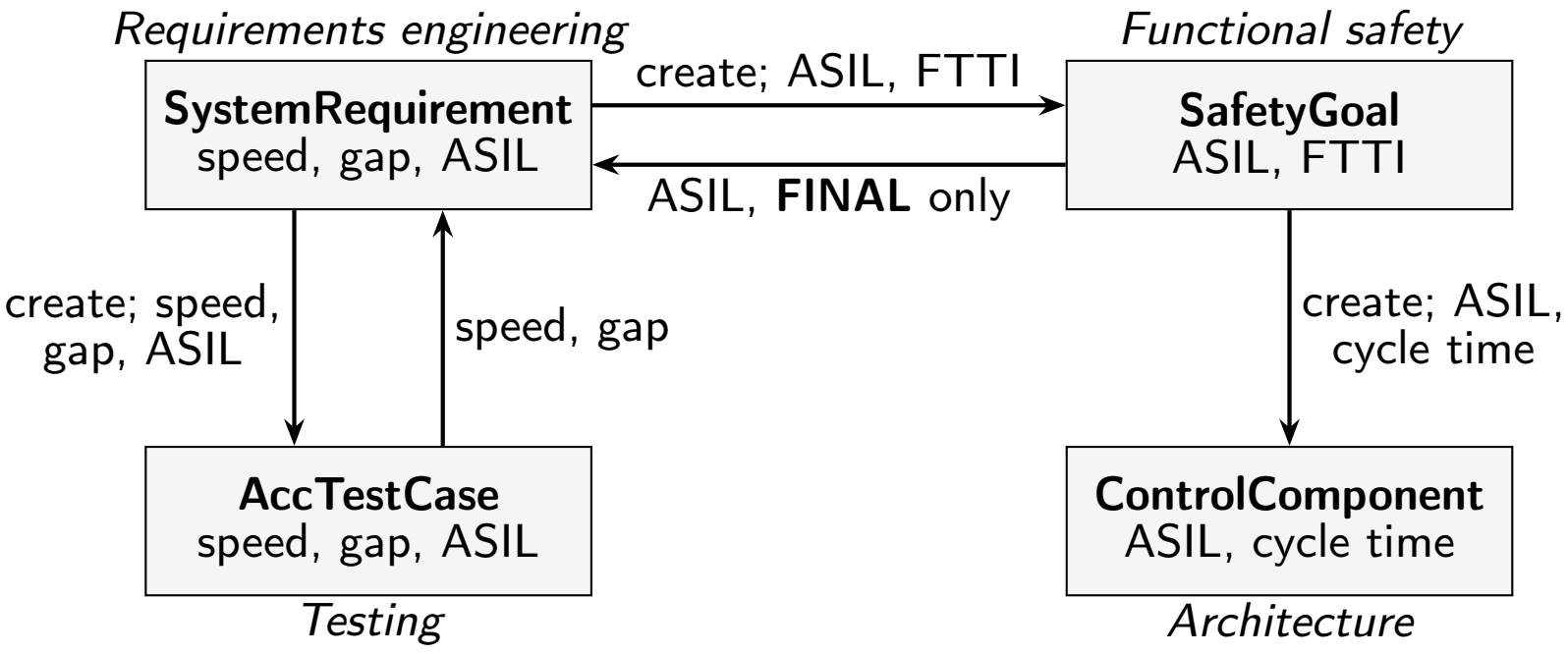

To evaluate beyond the running example, with longer chains, more stakeholders, and several cycles, we built a second case study inspired by the development of an adaptive cruise control (ACC) under a functional-safety process. It comprises four viewpoints and metamodels (Figure~\ref{fig:acc-overview}): a \texttt{SystemRequirement} (requirements engineering: maximum set speed, minimum time gap, integrity level ASIL), a \texttt{SafetyGoal} (functional safety: ASIL, fault-tolerance time), a \texttt{ControlComponent} (architecture: ASIL, cycle time), and an \texttt{AccTestCase} (testing: test speed, time gap, ASIL). Requirements create and update the safety goal and the test case. The safety goal creates and updates the control component, whose cycle time is derived from the fault-tolerance time, which in turn is derived from the time gap. Test-side corrections of speed and time gap are written back to the requirement. A safety reclassification of the ASIL is written back to the requirement only by a \texttt{FINAL} change, since lowering a requirement's integrity level without a final safety decision would be unacceptable. The case study thus contains a propagation chain of length three (test $\to$ requirements $\to$ safety $\to$ architecture) and two cycles (requirements--test--requirements and requirements--safety--requirements). It reuses the generic infrastructure unchanged; only metamodels and \texttt{Reactions} were added.

\subsection{Conformance Tests (EQ1--EQ5)}
\label{subsec:evaluation-conformance}

\paragraph{Design.} Tests on three levels were used. \emph{Framework tests} exercise the gate independently of any case study: the full $3\times3\times3$ matrix of source, change, and target maturity, missing and ambiguous maturity information under fail-open and fail-closed, initial target creation, consequential maturity, the history-based resolution, and the ledger (51 tests); 13 further tests cover the four strategies, including cancellation and interruption, and 8 tests cover syntax and generated code of \texttt{where maturity}. \emph{Case-study tests} run complete scenarios through generated \texttt{Reactions}, correspondences, maturity states, and scripted user interactions: 29 tests for the braking example and 8 for the ACC. The ACC tests target situations that the braking example does not contain: a creation chain over four artifacts, a release passing a reviewed intermediate artifact, attenuation by draft intermediate artifacts and its removal by promotion, termination of both cycles, the guarded safety reverse rule with \texttt{REVIEWED} and \texttt{FINAL} changes, and interleaved edits of two stakeholders with conflicting maturities. JaCoCo~\cite{jacoco} line coverage of the maturity-relevant components, measured for the original test suites, ranged from 70\,\% (\texttt{ChangePropagator}, which also contains unrelated propagation modes) to 94\,\%; the replication package contains the coverage configuration.

\paragraph{Results.} All 109 tests pass. \emph{EQ1:} every cell of the policy matrix matched Table~\ref{tab:maturity-propagation-policy}; in both case studies, withheld steps were not executed through a cyclic path. \emph{EQ2:} the guarded reverse rules of both case studies executed only for \texttt{FINAL} changes, also when the global policy allowed the step. \emph{EQ3:} consequential changes received the greatest lower bound of the three maturities; along the ACC chain, a \texttt{REVIEWED} test correction that passed a \texttt{DRAFT} requirement arrived at the safety goal as a \texttt{DRAFT} change and was withheld from the \texttt{REVIEWED} safety goal. After the requirement was promoted, the same kind of correction propagated through the whole chain. This is the attenuation predicted by Proposition~\ref{prop:termination}(c). \emph{EQ4:} with default maturities, all braking scenarios behaved as before the extension, including user correction and cancellation. \emph{EQ5:} the four strategies behaved as specified at both levels; withheld steps were recorded with their reason and features, discharged by a later executed step on the same edge, not discharged by steps on other edges or features, and cyclic echoes were classified as such.

As argued above, these results are largely expected by construction. Their value is to show that the realization implements the definitions, so that the comparison below measures the approach rather than implementation artifacts.

\subsection{Controlled Comparison (EQ6)}
\label{subsec:evaluation-comparison}

\paragraph{Configurations.} We compare four configurations that differ only in policy and strategy, on identical models, rules, and edit scripts. \textsc{Immediate} is conventional change-driven propagation (every step and every guard passes). \textsc{Release-only} propagates only changes that are at least \texttt{REVIEWED}, independently of the target; it approximates a workflow in which only reviewed or merged work is integrated, comparable to propagating at pull-request merge, and blocks the rest. \textsc{Maturity-aware} uses the policy of Definition~\ref{def:policy}, the guards, and the blocking strategy. \textsc{Maturity-aware+approval} additionally uses a scripted reviewer who approves every withheld \emph{released} (\texttt{REVIEWED} or \texttt{FINAL}) step and rejects withheld drafts. In all configurations, withheld steps are recorded in the ledger.

\paragraph{Workloads.} Industrial edit histories annotated with maturity are, to our knowledge, not available. We therefore generate synthetic edit scripts that follow a common pattern of engineering work: stakeholders explore before they release. Each stakeholder role works in \emph{episodes} on one attribute of its artifact: 0--4 exploratory \texttt{DRAFT} edits, followed by a release edit that is \texttt{REVIEWED} (probability 0.7) or \texttt{FINAL} (0.3) and that either settles on a new value or, with probability 0.3, reverts the exploration. After a release, the owner promotes the artifact with probability 0.25. Two episodes of different roles are always active, and their steps are interleaved, so several stakeholders change related artifacts concurrently. Initial artifact maturities are drawn per artifact (\texttt{DRAFT} 0.4, \texttt{REVIEWED} 0.4, \texttt{FINAL} 0.2). In the braking example, the roles are the mechanical, software, and validation engineer; in the ACC, the requirements, safety, and test engineer. Each script has 24 steps (on average 22.6 edits); each case study is run with 50 seeds, and all configurations replay the same 50 scripts.

\paragraph{Metrics.} After every step, an oracle that is independent of the rules checks all consistency relations of the case study (8 for braking, 7 for ACC). We measure: the number of \emph{propagated updates} (attribute values changed in an artifact other than the edited one); how many of them stem from exploratory edits; how many are later \emph{superseded}, i.e., differ from the attribute's value at the end of the script; \emph{writes into more mature artifacts}, i.e., propagated updates that Definition~\ref{def:policy} would not permit; the \emph{inconsistency extent} as the sum over all steps of violated relations (relation-steps), and the relations still violated at the end; \emph{open obligations} at the end and the mean \emph{obligation lifetime} in steps; \emph{disambiguation dialogs} raised by rules; \emph{approval requests}; and \emph{maturity actions}, i.e., release edits with a non-default maturity plus promotions, as a measure of the annotation effort. Since writes into more mature artifacts are defined by the policy, their absence under \textsc{Maturity-aware} holds by construction; the informative figures are how many such writes occur under the alternatives. For each metric, we compare \textsc{Maturity-aware} pairwise per seed with each other configuration using the two-sided Wilcoxon signed-rank test and report the matched-pairs rank-biserial correlation $r$ as effect size.

\begin{table}[t]
\centering
\caption{Mean per run over 50 seeds per case study (Imm.: \textsc{Immediate}, Rel.: \textsc{Release-only}, MA: \textsc{Maturity-aware}, MA+A: with approval). $^{*}$: MA differs from Imm.\ with $p<0.001$ (Wilcoxon signed-rank).}
\label{tab:experiment-results}
\scriptsize
\setlength{\tabcolsep}{2.8pt}
\begin{tabular}{@{}lrrrrrrrr@{}}
\toprule
 & \multicolumn{4}{c}{ACC} & \multicolumn{4}{c}{Braking} \\
\cmidrule(lr){2-5}\cmidrule(l){6-9}
 & Imm. & Rel. & MA & MA+A & Imm. & Rel. & MA & MA+A \\
\midrule
Propagated updates & 52.9 & 9.8 & 14.2$^{*}$ & 18.6 & 67.1 & 9.6 & 12.7$^{*}$ & 19.7 \\
\quad from exploratory edits & 36.1 & 0.0 & 5.7$^{*}$ & 5.7 & 46.1 & 0.0 & 3.7$^{*}$ & 3.7 \\
\quad later superseded & 40.1 & 4.8 & 8.8$^{*}$ & 11.5 & 58.1 & 5.0 & 8.1$^{*}$ & 13.7 \\
Writes into more mature artifacts & 29.5 & 1.9 & 0.0$^{*}$ & 2.2 & 32.7 & 1.4 & 0.0$^{*}$ & 2.3 \\
Inconsistency extent (relation-steps) & 0.0 & 48.9 & 47.6$^{*}$ & 36.0 & 0.0 & 45.2 & 44.2$^{*}$ & 32.5 \\
Violated relations at end & 0.0 & 2.3 & 2.5$^{*}$ & 1.8 & 0.0 & 2.1 & 2.4$^{*}$ & 1.6 \\
Open obligations at end & 0.0 & 6.2 & 3.7$^{*}$ & 2.2 & 0.0 & 5.3 & 3.4$^{*}$ & 1.9 \\
Mean obligation lifetime (steps) & -- & 4.6 & 4.8 & 4.5 & -- & 4.6 & 4.7 & 4.3 \\
Disambiguation dialogs & 0.0 & 0.0 & 0.0 & 0.0 & 7.4 & 0.7 & 0.7$^{*}$ & 2.0 \\
Approval requests & 0.0 & 0.0 & 0.0 & 6.9 & 0.0 & 0.0 & 0.0 & 10.2 \\
Maturity actions & 0.0 & 8.1 & 8.1$^{*}$ & 8.0 & 0.0 & 8.2 & 8.2$^{*}$ & 8.2 \\
\bottomrule
\end{tabular}
\end{table}

\paragraph{Results.} Table~\ref{tab:experiment-results} summarizes the results.

\emph{Benefits over immediate propagation.} Maturity-aware propagation reduced the propagated updates by 81\,\% (braking) and 73\,\% (ACC), and the updates that were later superseded by 86\,\% and 78\,\%. Under immediate propagation, about 30 updates per run (49\,\% and 56\,\% of all propagated updates) wrote a less mature change into a more mature artifact of another stakeholder, for example a draft into a reviewed or final test case; under the maturity-aware policy, none did. In the braking example, the disambiguation dialogs of the reverse software rules decreased from 7.4 to 0.7 per run, because exploratory software edits no longer triggered them. All differences to \textsc{Immediate} are significant ($p<10^{-8}$, $|r|=1.0$: the direction was the same for every seed).

\emph{Costs.} These benefits are paid for with inconsistency. Immediate propagation kept all relations consistent after every step, whereas under the maturity-aware policy, 44--48 relation-steps per run were inconsistent, and 2.4--2.5 relations were still violated at the end, in 48 and 49 of 50 runs. Withheld steps stayed open for 4.7--4.8 steps on average, and 3.4--3.7 obligations were still open at the end of a script. Most of these (2.9 of 3.4 in braking, 3.2 of 3.7 in ACC) were released changes into more mature targets, for example \texttt{REVIEWED} releases into \texttt{FINAL} artifacts, which by design wait for a final release, a promotion, or approval; the rest were rejected by guards. In addition, every released edit and promotion required a maturity decision, about 8 per run, compared with none under immediate propagation. The gate itself did not add measurable runtime; the mean time per commit was below 0.5\,ms in all configurations.

\emph{Comparison with release-only.} \textsc{Release-only} propagated even fewer updates (9.6 and 9.8 versus 12.7 and 14.2; $p<0.05$, $r=0.39$ and $0.49$). The difference stems from exploratory edits that update \emph{draft} artifacts, which the maturity-aware policy allows and \textsc{Release-only} blocks. Conversely, \textsc{Release-only} wrote reviewed changes into final artifacts 1.4--1.9 times per run ($p<10^{-4}$), and it left more obligations open (5.3 and 6.2 versus 3.4 and 3.7; $p<10^{-3}$, $r\approx-0.7$), because drafts into draft artifacts also became obligations. The inconsistency extent did not differ significantly ($p>0.6$). Hence, the maturity-aware policy does not reduce inconsistency compared with a release gate; its added value is that it protects more mature artifacts and keeps draft artifacts synchronized.

\emph{Effect of human approval.} With the scripted reviewer, the inconsistency extent fell by 24--27\,\% and the open obligations by 41--45\,\% compared with blocking, at the cost of 6.9 (ACC) and 10.2 (braking) approval requests per run; the approved steps are counted as writes into more mature artifacts, but with the consent of a human.

\paragraph{Answer to EQ6.} On these workloads, maturity-aware propagation removed most propagation of exploratory and later superseded information and all unapproved writes of less mature changes into more mature artifacts, and it reduced disambiguation dialogs. It did so by deliberately tolerating inconsistency, which remained explicit as obligations and required maturity decisions and approvals to be resolved. Whether this trade-off is beneficial depends on how costly a premature update of another stakeholder's artifact is compared with a tracked temporary inconsistency; Section~\ref{sec:discussion} discusses this.

\subsection{Threats to Validity}
\label{subsec:evaluation-threats-to-validity}

We discuss threats following Wohlin et al.~\cite{wohlin2012experimentation}.

\paragraph{Construct validity.} The approach assumes that declared maturity is a reliable proxy for readiness. If engineers declare drafts as \texttt{FINAL}, the approach propagates them like conventional propagation would, and protected artifacts can be overwritten; if they leave released work as \texttt{DRAFT}, propagation is withheld unnecessarily and obligations starve. The approach thus shifts responsibility to the declaration, which is why we consider fail-closed resolution, audit of maturity transitions, and the visibility of obligations important. The experiment measures counts of updates and relation-steps, not engineering effort or rework in hours. A superseded update is a proxy for wasted effort; an inconsistent relation-step does not distinguish a harmless from a harmful inconsistency. Writes into more mature artifacts are defined by our policy, so their absence under it is by construction. Maturity actions approximate the annotation effort but do not capture the time a review takes.

\paragraph{Internal validity.} The mechanism, the case studies, the workload generator, and the oracle were developed by the same authors, so the scenarios may favor the approach. To reduce this risk, the oracle checks the consistency relations independently of the rules; all configurations replay identical scripts; the generator parameters were fixed before the comparison and are reported; and the raw data and scripts are available for re-analysis with different parameters. Implementation faults cannot be excluded completely, but the conformance tests reduce this risk.

\paragraph{External validity.} The workloads are synthetic, and both case studies are small (three and four artifacts) and from the automotive domain. Real projects have more artifacts, longer editing sessions, other ratios of exploration and release, and engineers who react to pending obligations, which our scripts do not model. The absolute numbers should therefore not be generalized; the direction of the effects follows from the definitions and should carry over, but their magnitude depends on the ratio between exploratory and released edits. The three-level chain may not match the release states of every organization, although the definitions admit other scales. All results stem from one framework.

\paragraph{Conclusion validity.} The conformance tests are deterministic. For the comparison, we use paired non-parametric tests on 50 seeds per case study and report effect sizes; we did not correct for multiple comparisons, but the main differences to \textsc{Immediate} have $p<10^{-8}$. The seeds and parameters are fixed and published, so the numbers can be reproduced exactly.

\section{Related Work}
\label{sec:relatedwork}

Maturity-aware propagation deliberately \emph{delays} consistency restoration. We therefore relate it first to work on managing, tolerating, and restoring inconsistency, then to collaborative modeling and versioning, and finally to maturity notions in MDE and other fields. Table~\ref{tab:compnotion} summarizes the main differences.

\subsection{Inconsistency Management and Tolerance}
\label{subsec:rw-inconsistency}

Balzer argued early that inconsistencies should be tolerated rather than prevented, and proposed marking inconsistent data so that work can continue while the inconsistency stays visible~\cite{balzer1991tolerating}. Nuseibeh et al.\ framed inconsistency management as monitoring, diagnosing, and handling inconsistencies, where handling may mean ignoring, deferring, circumventing, ameliorating, or resolving them, depending on context, cost, and risk~\cite{nuseibeh2000leveraging,nuseibeh2001making}; Spanoudakis and Zisman survey the field~\cite{spanoudakis2001inconsistency}. More recent work applies inconsistency management to model-based systems engineering, where inconsistencies between heterogeneous engineering models are diagnosed and handled explicitly~\cite{feldmann2019managing}, and supports the handling step with repairs: Kretschmer et al.\ propagate a change within a model by repairing the inconsistencies it causes~\cite{kretschmer2021consistent}, Ohrndorf et al.\ recommend repairs derived from the model history~\cite{ohrndorf2021history}, and Marchezan et al.\ generate repair alternatives for inconsistent models~\cite{marchezan2023generating}. For models, incremental consistency checking detects inconsistencies instantly after each change~\cite{egyed2006instant,egyed2011automatically}, also globally across artifacts edited concurrently by several engineers~\cite{trols2022instant}; surveys cover UML and multi-view consistency management~\cite{lucas2009systematic,knapp2018multi} and cross-domain model-management tools~\cite{torres2021systematic}.

Our approach is an instance of the ``defer'' handling action, but it differs in two ways. First, it decides \emph{per propagation step} and \emph{per consistency relation} whether to restore consistency now, based on explicit, declared maturity rather than on the kind of inconsistency. Second, it operates on the restoring side: the inconsistency is not detected after the fact but arises because the engine knowingly withholds a restoration, which it records as an obligation (Definition~\ref{def:obligation}). Obligations play the role of Balzer's pollution markers for change-driven consistency preservation. Consistency checkers are complementary: they can report the inconsistencies that maturity-aware propagation tolerates. Repair approaches are complementary as well: they address \emph{how} an inconsistency can be resolved, whereas our approach decides \emph{when} a propagation step should resolve it.

\subsection{Model Synchronization and Bidirectional Transformations}
\label{subsec:rw-tgg}

Triple graph grammars~\cite{schurr1995specification} declaratively relate two modeling languages and derive incremental synchronizers from the specification~\cite{giese2009from}, with formal correctness and completeness results~\cite{hermann2015model} and techniques that avoid information loss during synchronization~\cite{fritsche2021avoiding}. Concurrent synchronization handles changes to both models at once and resolves conflicts formally or with user-specific strategies~\cite{hermann2012concurrent}, also in a fault-tolerant, search-based way~\cite{weidmann2020search}; benchmarks compare bidirectional transformation tools~\cite{anjorin2020benchmarking}. These approaches define \emph{how} consistency is restored and which result is correct; they synchronize whenever they are invoked. Maturity-aware propagation is orthogonal: it decides \emph{whether} a restoration step should happen now. Section~\ref{subsec:host-requirements} sketches how the gate and guards map to TGG synchronizers, where a guard would become an application condition and the handling strategy would complement conflict resolution.

\subsection{Networks of Models and Multi-View Consistency}
\label{subsec:rw-multiview}

Multi-view modeling approaches differ in how views are defined and how consistency among them is managed~\cite{cicchetti2019multi,bruneliere2019feature}; SUM-based approaches can be built in different ways~\cite{meier2020classifying}. When more than two models are related, consistency must be preserved across a network of binary relations~\cite{klare2018multi,stevens2020maintaining}, possibly specified through explicit commonalities~\cite{klare2019commonalities} or multi-ary relations~\cite{stunkel2021comprehensive}. In such networks, independently specified transformations may conflict or fail to terminate~\cite{klare2019categorization}; no universal execution strategy always terminates with a consistent result~\cite{klare2023termination}, practical strategies can at least explain failures~\cite{gleitze2021finding}, and restoration order can be planned like a build~\cite{stevens2020connecting}. Our approach builds on such a network (\vitruv) and inherits its termination properties; Section~\ref{subsec:convergence} shows that it adds no new non-termination and that maturity labels cannot oscillate. To our knowledge, none of these works conditions restoration on a readiness of changes or artifacts.

\subsection{Collaborative Modeling, Versioning, and Pull Requests}
\label{subsec:rw-collaborative}

Collaborative MDSE has been mapped systematically~\cite{franzago2018collaborative,david2021collaborative} and surveyed in industry, where practitioners report a need for better support of asynchronous collaboration and conflict management~\cite{david2023collaborative}. Model versioning detects and merges conflicts between concurrent changes~\cite{altmanninger2009survey,brosch2012introduction,taentzer2014fundamental}, often on the level of semantic edit operations~\cite{kehrer2011rule}; repositories such as EMFStore~\cite{koegel2010emfstore} and model indexers such as Hawk~\cite{barmpis2013hawk} support collaboration on large models, and fine-grained access control restricts which users may change which parts of a model~\cite{debreceni2019enforcing}. Version control and pull requests decide when a change set is \emph{integrated} into a shared line of development; maturity decides when information is \emph{ready to be consumed by other artifacts}. Section~\ref{subsec:discussion-pull-requests} discusses the relation in detail; the experiment's \textsc{Release-only} configuration approximates propagation at integration time. Access control is the closest mechanism in spirit, since it also restricts writes into artifacts of others; it does so by \emph{who} changes, whereas maturity restricts by \emph{how settled} a change is.

\subsection{Blended Modeling}
\label{subsec:rw-blended}

Blended modeling~\cite{david2023blended} lets several notations edit the same information and tolerates temporary inconsistencies between them during editing; checks are deferred depending on user actions and editing context. Maturity there is implicit, transient, and scoped to an editing session. Our approach makes maturity explicit and persistent across sessions and views, and uses it to decide per step and per rule. Both respond to the need to perform incomplete edits without being confronted with consistency restoration all the time.

\subsection{Maturity and Readiness Notions}
\label{subsec:rw-maturity}

The MDD Maturity Model~\cite{rios2006mdd} assesses an \emph{organization's} capability to apply MDD on five levels; it answers how mature an MDD practice is, not how mature a model or change is. Technology readiness levels~\cite{Kimmel2020TRA} use evidence-based levels as a precondition for integrating technologies into systems; like our approach, they gate progression on readiness, but on the level of technologies. Product lifecycle management assigns release states to product data and controls changes of released items~\cite{stark2022product}, and functional-safety and configuration-management standards require baselines and controlled change for released work products~\cite{iso2018road,ieee2012standard}. Our levels follow this practice and carry it into automated consistency preservation. Engineering change management studies how changes propagate through products and how costly late and unexpected changes are~\cite{eckert2004change,clarkson2004predicting,jarratt2011engineering,terwiesch1999managing}; the Advanced Engineering Change Impact Approach~\cite{martin2022advanced} structures change analysis and communication in MBSE methodologically. These works analyze or govern change propagation at the process level, whereas our approach controls executable consistency rules.

\subsection{Analogies from Database Systems}
\label{subsec:rw-databases}

Database systems allow constraints and triggers to be \emph{deferred} until the end of a transaction, so that intermediate states may violate constraints while the committed state must satisfy them~\cite{oracle_constraint_sqlrf,postgresql_set_constraints,postgresql_create_trigger,oracle_create_trigger_sqlrf}. A draft change resembles an uncommitted state. The analogy is limited: a transaction ends at a defined commit, after which all deferred checks are executed, whereas a draft in engineering may stay a draft for weeks, and a release may still be withheld from a final target. Our obligations therefore persist beyond a single transaction.

\begin{table*}[t]
\caption{Comparison of related approaches with maturity-aware consistency preservation.}
\label{tab:compnotion}
\footnotesize
\begin{tabular}{@{}p{0.2\textwidth}p{0.2\textwidth}p{0.21\textwidth}p{0.26\textwidth}@{}}
\toprule
Approach & Decides & Basis of the decision & Relation to this paper \\
\midrule
Inconsistency management~\cite{nuseibeh2000leveraging,balzer1991tolerating} & how to handle detected inconsistencies & kind, cost, and risk of the inconsistency & complementary; maturity is a basis for ``defer'', obligations make deferral visible \\
TGG / BX synchronization~\cite{giese2009from,hermann2012concurrent} & how to restore consistency & specification of the relation & orthogonal; gate and guards decide whether a step runs now \\
Transformation networks~\cite{klare2023termination,stevens2020maintaining} & order and termination of restoration & network topology & inherited; no new non-termination (Prop.~\ref{prop:termination}) \\
Versioning, pull requests~\cite{brosch2012introduction,taentzer2014fundamental} & when a change set is integrated & review and merge & complementary; integration vs.\ readiness for consumption \\
Blended modeling~\cite{david2023blended} & when checks run during editing & editing session & maturity explicit, persistent, per rule \\
MDD maturity model~\cite{rios2006mdd}, TRL~\cite{Kimmel2020TRA} & capability or technology readiness & assessment evidence & maturity of individual models and changes \\
\bottomrule
\end{tabular}
\end{table*}

\section{Discussion}
\label{sec:discussion}

\subsection{Interpretation of the Results}
\label{subsec:discussion-interpretation}

\paragraph{RQ1: When is immediate propagation of low-readiness changes problematic?} The experiment quantifies a situation that the running example illustrates: when stakeholders explore before they release and artifacts differ in maturity, immediate propagation spreads most exploratory values into other artifacts. About half of all propagated updates were writes of less mature changes into more mature artifacts, and most propagated updates were superseded later (Table~\ref{tab:experiment-results}). Immediate propagation is thus problematic exactly in the combination of exploration and maturity differences. When all artifacts are drafts, or when every edit is a release, the maturity-aware policy behaves like immediate propagation, because every step is mature (Proposition~\ref{prop:core}(b)). The experiment does not show how frequent the problematic combination is in practice; engineering-change studies suggest that unexpected change propagation is costly~\cite{eckert2004change,terwiesch1999managing}, but they do not measure it for model-driven consistency preservation.

\paragraph{The trade-off.} The approach trades premature updates for tolerated inconsistency. Under the maturity-aware policy, inconsistencies lasted several steps on average, and some remained open at the end of every script, mostly released changes waiting for a final target to accept them. We consider this an explicit and intended trade-off rather than a defect: an inconsistency that is recorded as an obligation, between a reviewed requirement and a final test case, is something the test owner can decide on; a test case silently overwritten by a draft is not. The trade-off is unattractive, however, when artifacts must be consistent at all times, for example when a downstream simulation runs continuously, or when maturity declarations are unreliable (Section~\ref{subsec:evaluation-threats-to-validity}). For such projects, the immediate policy remains available through configuration.

\paragraph{Policy versus release gate.} A simpler gate that propagates only released changes achieved similar reductions of propagated updates, but it still wrote reviewed changes into final artifacts and left draft artifacts unsynchronized, so it produced more open obligations. The target-oriented policy is, in this sense, a refinement of a release gate that respects what the receiving stakeholder has declared.

\paragraph{Separation of concerns.} The conceptual architecture (Figure~\ref{fig:conceptual-architecture}) separates the readiness decision (policy and guards) from the handling of non-mature steps (strategies) and from their bookkeeping (ledger). These concerns are separate components that interact only through the classification of a step as non-mature or of a guard as rejected, and through the hooks of the host framework. This separation allowed us to switch between blocking and approval in the experiment without changing any rule, and to test the complete policy matrix independently of any handling behavior. The global policy and the guards address two granularities. The policy prevents a class of premature propagations on every edge without being encoded in every rule; the guard lets a methodologist require a stricter condition for one relation, such as the safety-relevant reverse updates in both case studies. Because guards only remove executions (Proposition~\ref{prop:core}(c)), they can be added to existing specifications without risk of new behavior.

\subsection{Human--Machine Collaboration in Industry~5.0}
\label{subsec:discussion-industry50}

Industry~5.0 puts humans back at the center of production and engineering, with technology supporting rather than replacing their decisions~\cite{breque2021industry,xu2021industry,leng2022industry}. Consistency preservation engines are automation that acts on the artifacts of many engineers at once. Maturity-aware propagation assigns the engineers explicit decision rights over this automation:
(i)~the \emph{author} of a change decides, by its maturity, how far it may travel;
(ii)~the \emph{owner} of an artifact decides, by its maturity, what may change it automatically;
(iii)~the \emph{methodologist} decides, by guards, which relations require stricter conditions; and
(iv)~a \emph{reviewer} decides, through the approval strategy, about the cases in between.
The engine executes what these decisions permit and keeps a record of what it withheld. In the experiment, the approval strategy shows the resulting division of labor: the engine handles most propagation automatically, while a human decides on about 7--10 released changes per script that would otherwise wait. This is a concrete form of human--machine collaboration on engineering models in which the machine adapts its behavior to declared human intent instead of overriding it. Whether engineers perceive this as relief or as additional administrative burden has to be studied with users; the 8 maturity actions per script indicate the order of magnitude of the additional decisions.

\subsection{Implementation Status and Practical Applicability}
\label{subsec:discussion-applicability}

Table~\ref{tab:maturity-implementation-status} lists which capabilities needed for practical deployment exist. The core mechanism, including the fail-closed mode and the obligation ledger added in this revision, is implemented and tested. Missing are the capabilities that make it usable for engineers rather than for methodologists: a user interface that shows maturity and pending obligations, a persistent ledger, and an audit trail recording who approved or promoted what and on what basis. Without them, the approach is applicable in research prototypes and in projects that can script their maturity decisions, as in our experiment, but not yet in day-to-day industrial use. We therefore do not claim practical benefits beyond the effects measured in Section~\ref{subsec:evaluation-comparison}.

\begin{table}[t]
\centering
\caption{Implementation status of the capabilities needed for practical use.}
\label{tab:maturity-implementation-status}
\small
\begin{tabular}{@{}p{0.55\textwidth}p{0.36\textwidth}@{}}
\toprule
Capability & Status \\
\midrule
Maturity on changes and artifacts; global policy; guards; strategies & implemented and tested \\
Fail-closed resolution; pluggable policy & implemented and tested \\
Obligation ledger with echo classification & implemented (in memory) \\
Approval dialog (accept, deny, delay, cancel) & implemented (programmatic \texttt{UserInteractor}) \\
Persistent, resumable ledger across sessions & not implemented \\
Maturity badges, obligation dashboard, change-impact preview & not implemented \\
Audit trail of who approved or promoted, and why & partially: dated transitions only \\
Multi-dimensional scales & formalized; not implemented \\
\bottomrule
\end{tabular}
\end{table}

\subsection{Extending the Maturity Scale}
\label{subsec:discussion-generalizability}

Maturity scales differ between organizations. Since the definitions and properties hold for any finite bounded lattice (Section~\ref{subsec:maturity-lattice}), changing the scale requires no change of the approach, but three consequences should be considered. First, \emph{more levels} on a chain, for example \texttt{DRAFT} $\prec$ \texttt{IN\_REVIEW} $\prec$ \texttt{REVIEWED} $\prec$ \texttt{RELEASED} $\prec$ \texttt{FINAL}, refine the decisions: P1 still compares change and target, and P2 still refers to the extremes. More levels lengthen chains of attenuation and thus the maximum number of label changes ($h$ in Proposition~\ref{prop:termination}). Second, \emph{multiple dimensions}, such as review and validation status, are modeled as a product lattice; then a change must be at least as mature as the target in every dimension, which makes the policy stricter than for each dimension alone, and the consequential maturity is the componentwise minimum. Third, \emph{organizations may wish to weaken P2} or to make it refer to other levels than the extremes. This is a policy change that the realization supports through the pluggable \texttt{MaturityPropagationPolicy}; the properties of Section~\ref{subsec:formal-properties} do not depend on P2. In the realization, the scale itself is an Ecore enumeration with a fixed order; replacing it by a configurable lattice requires changing the enumeration, the rank function, the meet operation, and the \texttt{where maturity} grammar, and has not been done.

\subsection{Relation to Pull-Request-Based Development (RQ3)}
\label{subsec:discussion-pull-requests}

A natural objection is that premature propagation could be prevented by branch-based version control: immature work stays on a branch and is integrated through a pull request after review. Pull requests and maturity operate on different layers. A pull request gates the \emph{integration} of a change set into a shared line of development; it is coarse-grained and does not know which consistency rules a merge will trigger. Maturity gates \emph{automated propagation} per change and per relation. Three differences follow. \emph{Granularity:} one edit can propagate to the targets for which it is mature and be withheld from the others, whereas a pull request integrates or withholds a change set as a whole. \emph{Semantics:} a guard such as \texttt{where maturity FINAL} conditions a specific relation, which a repository-level status check cannot express. \emph{Independence:} a change set can be merged and still be \texttt{DRAFT} for propagation, and an artifact can be \texttt{FINAL} in a project without pull requests. The \textsc{Release-only} configuration of the experiment approximates propagation at integration time. Compared with it, the maturity-aware policy additionally protected final artifacts and synchronized draft artifacts, with a similar inconsistency extent (Section~\ref{subsec:evaluation-comparison}). The two mechanisms are therefore complementary. Pull requests can govern when change sets enter the shared line, and maturity governs whether their content is propagated to other models. A tight coupling, for example deriving a change's maturity from the review state of its pull request, would require binding approvals to immutable revisions and invalidating them when the source changes, which the current maturity history does not support. Table~\ref{tab:pr-mapping} summarizes the correspondence of concepts.

\begin{table}[t]
\centering
\caption{Pull-request concepts and their closest maturity-aware counterparts.}
\label{tab:pr-mapping}
\small
\begin{tabular}{@{}p{0.22\textwidth}p{0.36\textwidth}p{0.32\textwidth}@{}}
\toprule
Pull-request concept & Maturity-aware counterpart & Relationship \\
\midrule
Change set / commit & transactional / atomic change & similar grouping, different scope \\
Reviewer approval & review evidence; may motivate a promotion & related but distinct events \\
Status check & global policy & both automatic gates, different targets \\
Protected branch & \texttt{FINAL} target; P2 & analogous intent \\
Merge & \emph{not} a promotion to \texttt{FINAL} & explicitly distinguished \\
Branch, rebase, revert & no counterpart & not addressed \\
\bottomrule
\end{tabular}
\end{table}

\subsection{Limitations}
\label{subsec:discussion-limitations}

Beyond the threats to validity, three limitations concern the approach itself. First, it relies on the correctness of maturity declarations and does not verify them; linking maturity transitions to review evidence and reviewer identity is future work. Second, it does not restore consistency automatically after a withheld step; it makes the obligation visible and leaves the decision to humans, which can lead to starvation if nobody acts. Third, attenuation along chains can withhold information from artifacts that its author meant to reach, if intermediate artifacts are left as drafts; the ledger shows such cases, but promoting the intermediate artifacts remains a human task.

\section{Conclusion and Future Work}
\label{sec:conclusion}

This paper introduced maturity as a control dimension of change-driven inter-model consistency preservation. Artifacts and changes carry maturity levels from a bounded lattice; a global policy derived from two principles decides whether a change may update a target; rule-local guards add stricter conditions to selected relations; handling strategies decide about withheld steps, which are recorded as obligations; and consequential changes receive the greatest lower bound of the maturities they depend on. The approach is backward compatible, adds no non-termination to a propagation network, and cannot raise maturity through cycles. Its realization in \vitruv was validated by conformance tests on two case studies. A controlled comparison on 100 synthetic multi-stakeholder edit scripts showed that, compared with immediate propagation, it reduced propagated updates by 73--81\,\% and avoided all unapproved writes of less mature changes into more mature artifacts. The price was tolerated, tracked inconsistency and additional maturity decisions.

Future work addresses the gaps identified above. First, we plan to evaluate the approach with engineers and real edit histories, measuring effort, rework, and perceived workload instead of proxies. Second, we will make the obligation ledger persistent and visible in modeling tools, together with an audit trail that links maturity transitions to reviewers and evidence. Third, we plan to support configurable and multi-dimensional maturity scales in the realization and to couple maturity with version-control review. Fourth, we will transfer the approach to a second consistency framework, such as a TGG-based synchronizer, to test the host requirements of Section~\ref{subsec:host-requirements}.

\backmatter

\bmhead{Data Availability}
The extended \vitruv framework, both case studies (metamodels, \texttt{Reactions} specifications, and integration tests), the experiment, the raw per-run data, and the analysis script are archived on Zenodo with the persistent DOI \href{https://doi.org/10.5281/zenodo.25521562}{10.5281/zenodo.25521562}~\cite{reviewpackage2026}. The repository README describes how to build the workspace and how to reproduce every number reported in Section~\ref{sec:evaluation}.

\bmhead{Acknowledgements}

This work was supported by the DFG (German Research
Foundation) with the Collaborative Research Center “Convide” — SFB 1608 —
501798263 and funded by the topic Engineering Secure Systems, KASTEL Security
Research Labs by the Helmholtz Association (HGF).  AI assistant Claude (Anthropic) was used for checking the
text of this manuscript, and for code review. All generated
revisions were reviewed and revised by the authors.

\bibliography{sosymrefs_afterrevision}

\end{document}